\documentclass[11pt]{article}
\usepackage[letterpaper,margin=1in]{geometry}
\usepackage{amsmath,amssymb,booktabs,graphicx,newtxtext,newtxmath}
\usepackage[font=small,labelfont=bf]{caption}
\usepackage[colorlinks=true,allcolors=black]{hyperref}
\input{algorithm-layout}
\usepackage{etoolbox}
\apptocmd{\thebibliography}{\setlength{\itemsep}{2pt plus .5pt minus .5pt}\raggedright}{}{}
\newcommand{\EquiformerTitle}{Preserving Attention Normalization and Atomic Forces \mbox{in Graph-Parallel Equiformer}}
\hypersetup{pdftitle={\EquiformerTitle}}

\newcommand{\EquiformerCodeAvailability}{Code and numerical checks are available at
  \href{https://github.com/Pukcuas/Graph-Parallel-Equiformer}{\nolinkurl{github.com/Pukcuas/Graph-Parallel-Equiformer}}.}
\title{\fontsize{15.5pt}{19pt}\selectfont \EquiformerTitle}
\author{Zhihao Wang\\[2pt]
  \normalsize University of Science and Technology of China\\
  \small\href{mailto:wangzh_pukcuas@mail.ustc.edu.cn}{\nolinkurl{wangzh_pukcuas@mail.ustc.edu.cn}}}
\hypersetup{pdfauthor={Zhihao Wang}}
\date{}
\begin{document}
\maketitle
\suppressfloats[t]
\begin{abstract}
Whole-structure distributed data parallelism (DDP) places every edge activation for an atomic structure on one GPU. We split the original Equiformer by destination atom. Its owner normalizes attention over the atom's complete incoming neighborhood and shares the updated atom features once per block. An atom's position also enters interactions on devices that own its neighbors. We sum the energy derivatives with respect to these coordinate copies to recover the force and differentiate through the sum to train on force labels. Across three consecutive FP64 updates on MD17 aspirin, forces and parameter gradients agree with a single GPU to within $10^{-12}$ in scaled maximum error. On eight RTX~4090 GPUs, the largest reduction in peak memory per GPU on matched OC20 supercells is 83.1\%, from 22.54 to 3.82~GiB. The same optimizer step runs $2.20\times$ faster. The partition fits 23,908 atoms in one connected supercell, $6.04\times$ the DDP limit. DDP gives the highest throughput on the OC20 IS2RE 100k training schedule, where the selected checkpoints span 0.56~meV in validation energy MAE on the in-distribution split. On QM9, partitioning reduces median peak allocation per GPU by 65.1\% relative to eight-GPU DDP over the first 48 epochs of polarizability training.
\ifdefined\EquiformerCodeAvailability\EquiformerCodeAvailability\fi
\end{abstract}

\section{Introduction}
\label{sec:intro}
Rotating a molecule leaves its energy unchanged and rotates the force on each atom. Equiformer builds these transformation rules into its features and attention~\cite{equiformer}. In whole-structure distributed data parallelism (DDP), one GPU holds the edge activations for an entire structure, even at a local batch size of one. Sharing the structure across devices can reduce that peak, provided each atom can still use the features of every neighbor that enters its attention calculation.

EquiformerV2 extends the range of angular degrees used in the model~\cite{equiformerv2}. EquiformerV3 studies software efficiency alongside changes to attention and nonlinearities~\cite{equiformerv3}. For atomistic models with higher-order interactions, Sriram et al.\ distribute the work of DimeNet++ and GemNet across GPUs~\cite{graphparallel}. We study how to distribute the edge activations of a fixed Equiformer while preserving the computation that produces both an energy and its derivative.

\begin{figure*}[t]
\centering
\includegraphics[width=\linewidth]{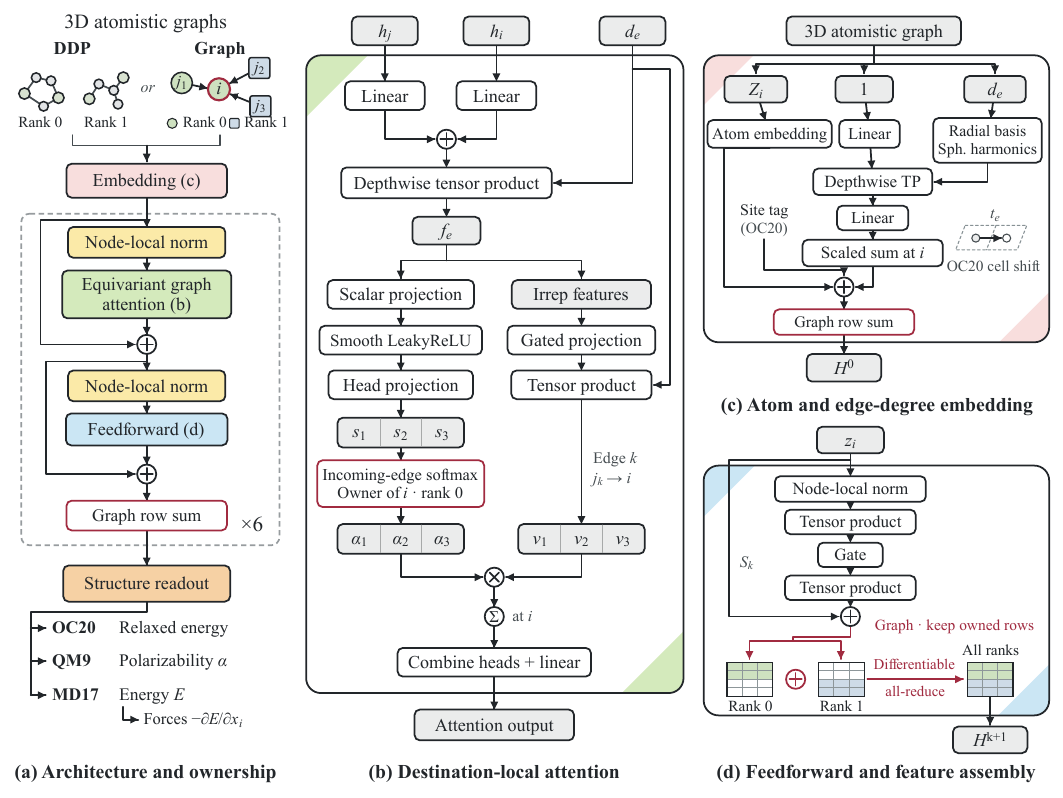}
\caption{\textbf{Equiformer under whole-structure and graph parallelism.} (a) DDP assigns whole structures to ranks. Graph assigns destination atoms within each structure. (b) For each head, the owner of $i$ applies one softmax to all incoming scores $s_{ji}$ and weights the edge values by $\alpha_{ji}$. (c) Each owner adds the atom and edge-degree embeddings for its atoms. (d) A sum of owned rows gives every rank the complete atom features after embedding and after each attention and feedforward block.}
\label{fig:pipeline}
\end{figure*}

Consider an atom with two incoming edges, one on each of two GPUs. If each GPU applies its own softmax, both edges receive weight one, whatever their scores. Assigning both edges to the destination's owner restores the head's denominator (Fig.~\ref{fig:pipeline}). The owner finishes the block locally and exchanges its updated features before the next layer. To obtain the force on the same atom, we collect the energy derivatives from every device on which its position enters an interaction as a source or destination.

\begin{samepage}
The main contributions of this paper are as follows.
\begin{itemize}
\item \textbf{Exact attention with one forward feature exchange per block.} Each GPU keeps the edge activations for its destinations. A sum of complete atom rows reconstructs the next block's input. The ownership mask commutes with rotations of the feature components on a fixed graph (Appendix~\ref{app:method}).
\item \textbf{Force training across ownership boundaries.} Summing coordinate derivatives recovers the force. The loss weights account for whether predictions are disjoint or replicated. Over three consecutive FP64 updates on MD17 aspirin, both distributed modes match single-GPU forces and parameter gradients to within $10^{-12}$ in scaled maximum error (Table~\ref{tab:verification}).
\item \textbf{Up to 83.1\% lower peak memory per GPU.} For the same OC20 supercell and FP32 model on eight GPUs, peak allocation drops from 22.54 to 3.82~GiB per device. The maximum trainable supercell grows from 3,956 atoms with DDP to 23,908 with the partition (Fig.~\ref{fig:capacity-scaling}). On a fixed batch of 11 independent structures, DDP gives shorter steps at every multi-GPU count tested (Table~\ref{tab:scaling-phases}).
\end{itemize}
\end{samepage}

\section{Related work}
\label{sec:related}
\paragraph{Interactions on atomic graphs.}
Atomic graphs of equal size can require different amounts of work per layer. GemNet combines directions from multiple edges~\cite{gemnet}, and SphereNet describes each message using distances, angles and torsions~\cite{spherenet}. GemNet-OC compares graph models across OC20 subsets that differ in system size, chemical diversity and domain shift~\cite{gemnetoc}. On a periodic slab, an image can supply another edge without adding an atom to the batch. We report both counts for each device.

\paragraph{Representations at an atom.}
PaiNN passes scalar and vector features~\cite{painn}. EGNN uses invariant edge messages to update both features and coordinates~\cite{egnn}. ViSNet couples vector and scalar channels to encode molecular geometry~\cite{visnet}, and TensorNet uses Cartesian rank-two tensors~\cite{tensornet}. Spherical channels represent a function of direction at each atom~\cite{scn}. In e3nn, tensor products couple irreducible representations of different degrees~\cite{e3nn}. A Fourier basis gives one way to compute a Gaunt tensor product~\cite{gaunt}, and specialized sparse GPU kernels can accelerate Clebsch--Gordan products~\cite{sparsekernels}.
For each Hamiltonian block $H$, TraceGrad learns invariant features supervised by $\operatorname{tr}(HH^\dagger)$ and differentiates them to obtain $\mathrm{SO}(3)$-equivariant representations~\cite{tracegrad}. NextHAM uses an $\mathrm{E}(3)$-equivariant transformer to correct a zeroth-step Hamiltonian built from the initial electron density~\cite{nextham}.
Our partition keeps all angular components of each Equiformer atom together, so its owner can apply the backbone's original operators to the complete feature row.

\paragraph{Attention neighborhoods.}
TorchMD-Net models molecular potentials with equivariant attention~\cite{torchmd}. So3krates computes attention in spherical harmonic coordinates, so interacting atoms can be far apart in Euclidean space~\cite{so3krates}. Equiformer's invariant weights combine equivariant values over all directed edges entering an atom~\cite{equiformer}. An edge-aligned frame reduces $\mathrm{SO}(3)$ convolutions to $\mathrm{SO}(2)$ operations~\cite{escn}. EquiformerV2 uses this construction for higher-degree features and revises block normalization and activation~\cite{equiformerv2}. EquiformerV3 measures software speedups alongside changes to the attention cutoff and spherical activation~\cite{equiformerv3}. We use the original Equiformer attention and cutoff in every mode, and place the complete incoming neighborhood on the destination's device.

\paragraph{Distributing a force evaluation.}
NequIP differentiates a scalar energy learned from equivariant features to obtain forces~\cite{nequip}. MACE increases the body order of a message~\cite{mace}. Allegro's strictly local equivariant representations avoid message passing between atom centers~\cite{allegro} and have been used in large-scale biomolecular dynamics simulations~\cite{sc23}. For multilayer potentials, SevenNet communicates between spatial domains during molecular dynamics~\cite{sevennet}. Xia and Jiang distribute the descriptor calculation across domains~\cite{reannparallel}, and Tessera exchanges boundary features as an equivariant attention model follows a moving geometry~\cite{tessera}. MD17 force training adds a backward pass through the predicted forces to update the energy-model parameters.

\paragraph{Distributing a training update.}
P3 couples graph partitioning with pipelined push and pull operations~\cite{p3}. SALIENT pipelines sampling and minibatch preparation~\cite{salient}, and BNS-GCN samples boundary nodes to reduce communication~\cite{bns}. PipeGCN overlaps transfers with computation and analyzes feature and gradient staleness~\cite{pipegcn}. SAR reduces backward-pass memory by reconstructing and freeing one part of the computation graph at a time~\cite{sar}. Our partition assigns edge activations during the forward pass and supplies current atom features to every attention block. Sriram et al.~\cite{graphparallel} distribute higher-order interactions in DimeNet++ and GemNet to train larger models. With a fixed model, DDP assigns complete structures to each worker and averages parameter gradients~\cite{ddp}. Our graph-parallel worker owns incoming neighborhoods within each structure and exchanges atom features between blocks.

\section{Methodology}
\label{sec:method}

We compare three ways to execute one Equiformer optimizer update on an ordered batch of atomic structures (Fig.~\ref{fig:pipeline}). Each produces one scalar per structure and, on MD17, a force vector for every atom. Single runs the original model on one GPU. With $P$ devices, whole-structure distributed data parallelism (DDP) assigns each worker complete structures. Graph parallelism (Graph) assigns it all interactions \emph{entering} a subset of the atoms in each structure.

\subsection{The unit of attention is a destination atom}
\label{sec:method-attention}
Let $e:j\!\to\!i$ be a directed interaction and $\mathcal I(i)$ the list of edges entering atom $i$. On OC20, two periodic images of atom $j$ can contribute distinct edges to $i$. The displacement is $\mathbf d_e=\mathbf x_j-\mathbf x_i+\mathbf t_e$, where $\mathbf t_e$ translates the source to the appropriate image. Molecular graphs use $\mathbf t_e=\mathbf 0$ and directed neighbors within 5~\AA. The edge length determines its radial features and spherical harmonics of its direction supply its angular features. For each head, the original Equiformer combines these features with the endpoint states to produce a scalar logit $s_e$ and an equivariant value $v_e$~\cite{equiformer}.

\begin{figure*}[t]
\centering
\includegraphics[width=\linewidth]{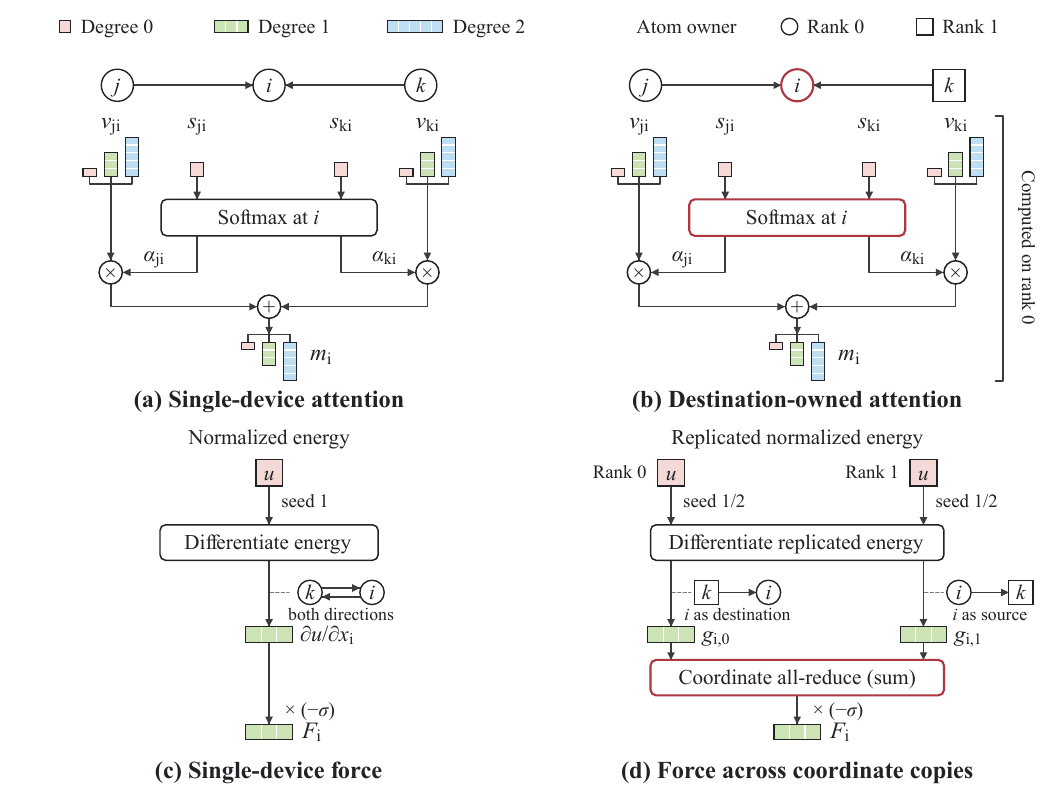}
\caption{\textbf{Attention and force on the same atom in single-device and graph-parallel Equiformer.}
(a,b) The two incoming scores share one softmax at $i$ before attention dropout. The destination owner computes the score from the remote source $k$ in (b). Each colored strip contains the $2\ell+1$ components of one degree-$\ell$ multiplet.
(c,d) A seed of $1/2$ on each of the two normalized energy replicas differentiates one energy $u$ in total. Summing the partial coordinate derivatives gives the MD17 force $\widehat{\mathbf F}_i=-\sigma(\mathbf g_{i,0}+\mathbf g_{i,1})$, where $\sigma$ is the training energy standard deviation.}
\label{fig:attention-force-operators}
\end{figure*}

Suppressing the head index, the message before attention dropout is
\begin{equation}
 Z_i=\sum_{e\in\mathcal I(i)}\exp s_e,\qquad
 m_i=\sum_{e\in\mathcal I(i)}\frac{\exp s_e}{Z_i}\,v_e .
 \label{eq:attn}
\end{equation}
Every incoming edge of $i$ shares the denominator $Z_i$. We set the message to zero for an empty neighborhood. Partitioning the edges of a nonempty neighborhood between ranks would require combining their softmax masses. Graph keeps the entire list $\mathcal I(i)$ on one rank. In Fig.~\ref{fig:attention-force-operators}(b), the owner reads its copy of the remote source $k$'s feature and computes the denominator and message $m_i$ from the same inputs as Single in panel~(a). Whole structures already have disjoint neighborhoods, so DDP needs no exchange of atom features.

\paragraph{From a directed edge to a head output (Figure~\ref{fig:pipeline}b).}
The block normalizes the atom states, applies separate learned projections to the source and destination, and adds the results on the edge. Radial features weight a depthwise tensor product with spherical harmonics of $\mathbf d_e$. The score branch applies a scalar projection, a smooth leaky activation and a learned inner product to obtain a logit for each head. The value branch applies a gated projection and a second tensor product to obtain $v_e$. The scalar weight in Eq.~\eqref{eq:attn} multiplies every component of the head's value. After summing at $i$, the block combines the heads and projects back to the input representation for the attention residual. Current source features suffice to evaluate all these edge operations on the destination owner.

\subsection{Reconstructing the graph between blocks}
\label{sec:method-assembly}
We partition the atoms within each structure by running METIS on the undirected adjacency~\cite{metis}. On OC20, rank zero constructs and broadcasts the owner map. On QM9 and MD17 we store the map with each prepared geometry. We then assign the \emph{original directed} edges by destination. Rank $r$ owns atoms $V_r$ and evaluates edges $E_r=\{e:j\!\to\!i\mid i\in V_r\}$. These sets partition the full edge list, including periodic images and edges between owners. A small molecule can leave a rank with no destinations. That rank contributes zeros to the same collectives.

Let $H^k$ contain one row per atom at the input to block $k$, and let $M_r$ be a diagonal matrix with a one on the rows owned by $r$ and zeros elsewhere. Thus $\sum_r M_r=I$. Every rank starts the block with the same $H^k$. It evaluates the unchanged block $\mathcal B_k$ on $E_r$, keeps the owned output rows, and assembles the next state by a differentiable sum across ranks,
\begin{equation}
 H^{k+1}=\sum_{r=1}^{P} M_r\,\mathcal B_k(H^k,E_r).
 \label{eq:collective}
\end{equation}
On an owned row $i$, the block reads the same source features as Single and sees all of $\mathcal I(i)$ in Eq.~\eqref{eq:attn}. The residual, feedforward and normalization operations then act on that row. On other rows $M_r$ removes the output, including any value carried by a residual. Exactly one rank contributes each row to the sum. Rotations act on the feature components within a row, so they commute with the mask that selects whole rows.

\paragraph{Initializing the rows (Figure~\ref{fig:pipeline}c).}
The starting state combines chemical identity with the geometry of a neighborhood. Let $A(Z_i)$ be the embedding of element $Z_i$, and write $t_i$ for the learned site-tag embedding on OC20 or zero on the molecular tasks. The degree embedding projects a constant scalar into source features, couples these to each edge's harmonics with radial weights, and projects the result into the atom representation. Denote the resulting edge contribution by $q_e$. With the backbone's fixed neighbor scaling $c_{\rm nbr}$, the reference row is
\begin{equation}
 H_i^0=A(Z_i)+t_i+c_{\rm nbr}\sum_{e\in\mathcal I(i)}q_e .
\end{equation}
Sites with equal coordination numbers can have different degree embeddings because $q_e$ depends on edge length and direction. The owner of $i$ evaluates the full geometric sum and adds the type and tag terms once before masking. An isolated atom has an empty geometric sum. Its owner still contributes its type embedding, so the subsequent blocks can use its feature row on every rank.

\paragraph{Closing the residual block (Figure~\ref{fig:pipeline}d).}
Write $z_i$ for the input state plus the projected attention output, and $a_i^{\rm attr}$ for the node attribute used by the tensor products. After a second node-local normalization, the feedforward path applies a tensor product, a gate and a second tensor product. In the gate, scalar channels use SiLU and scalar sigmoid gates multiply the higher-degree channels. Because the gate scales an entire multiplet, it can rescale a vector without selecting a Cartesian direction. With $T_1,T_2$ denoting the two learned tensor products, one output row has the form
\begin{align}
 v_i^{\rm ff} &= \operatorname{Gate}\big(T_1(\operatorname{Norm}(z_i),a_i^{\rm attr})\big),\notag\\
 H_i^{k+1} &= S_k(z_i)+T_2(v_i^{\rm ff},a_i^{\rm attr}).
\end{align}
The shortcut $S_k$ is the identity when the representations agree and a learned equivariant projection otherwise. The final OC20 block, for example, maps scalars and vectors to 512 scalars. Each feedforward operation needs just the current atom row. A remote atom first uses the updated row as a source in the next block, so the single feature sum in Eq.~\eqref{eq:collective} covers both residual paths.

\paragraph{Reading out one scalar per structure.}
After the last block, the node-local head returns a scalar $a_i$ per atom. For structure $g$ with atoms $V_g$, its normalized prediction is
\begin{equation}
 u_g=c\sum_{r=1}^{P}\ \sum_{i\in V_g\cap V_r}a_i ,
 \label{eq:method-readout}
\end{equation}
where $c$ is the backbone's fixed pooling scale. The inner sum uses owned atoms once, even though their features are now available on every device. A final sum gives each rank the same $u_g$.

\paragraph{Conditions for reconstruction.}
In exact arithmetic the partition reconstructs Single's features for the same directed graph, weights and stochastic masks with node-local normalization. The sample identifier, within-structure edge ordinal, head, block, epoch and run seed determine each attention-dropout mask. An edge keeps its mask when it moves between ranks or microbatches. The molecular implementation also preserves destination order in segmented reductions. Floating-point sums can depend on the order of addition. Section~\ref{sec:exp-verification} compares individual outputs and gradients at matched updates, and Section~\ref{sec:oc20-results} follows the trained models over epochs.

\subsection{One global batch, one optimizer update}
\label{sec:method-update}
The global batch $\mathcal G$ contains $B$ real structures in a fixed order. If $\ell_g$ is the loss of structure $g$, Single accumulates gradients of $L=B^{-1}\sum_{g\in\mathcal G}\ell_g$ over microbatches and takes one AdamW step~\cite{adamw}. DDP and Graph use the same batch and update count. Their local loss weights depend on whether each prediction appears on one rank or on every rank.

\paragraph{Disjoint predictions in DDP.}
Each rank receives a strided slice $\mathcal G_r$ of the global order. DDP averages parameter gradients over $P$ ranks~\cite{ddp}, so scaling the local loss sum on rank $r$ by $P/B$ gives
\begin{equation}
 \frac{1}{P}\sum_{r=1}^{P}\nabla_\theta
 \left(\frac{P}{B}\sum_{g\in\mathcal G_r}\ell_g\right)
 =\nabla_\theta L .
 \label{eq:method-ddp}
\end{equation}
Computing a separate mean on each rank would give examples on the least populated ranks more weight. We use the actual $B$ throughout a short final batch. Padding carries zero weight in the loss and metrics and keeps every rank in the same collective schedule.

\paragraph{Replicated predictions in Graph.}
Here every rank evaluates the same $L$ on the same predictions. Temporarily write the parameter copies as $\theta_1,\ldots,\theta_P$, and let $L_*$ denote \emph{one} copy of this loss as a function of those parameters. The backward rule of a sum replicated on every rank adds the incoming derivatives from every use of its output. Seeding all $P$ loss copies therefore gives rank $r$ the local parameter derivative $P\,\partial_{\theta_r} L_*$. The parameter-gradient average then yields $\sum_r\partial_{\theta_r} L_*$, exactly the derivative of $L_*(\theta,\ldots,\theta)$ with shared parameters. Each Graph rank therefore backpropagates its summed loss with weight $1/B$, compared with $P/B$ for disjoint-sample DDP.

Both distributed modes delay the parameter-gradient average until the final microbatch. Graph still performs its feature sums inside every microbatch because the next block needs their outputs. Once accumulation is complete, the optimizer sees one gradient and advances once. Algorithm~\ref{alg:matched-update} gives the update in execution order, including the case of a rank with zero real examples. At evaluation, DDP counts disjoint structures and Graph records one copy of each replicated prediction.

\subsection{Differentiating energy across owners}
\label{sec:method-forces}
QM9 polarizability and OC20 relaxed energy use the scalar readout directly. MD17 instead asks for the potential energy \emph{and its slope} at each geometry~\cite{md17}. With training-energy mean $\mu$ and standard deviation $\sigma$, the model predicts physical energy $\widehat E_g=\mu+\sigma u_g$. Its force at atom $i$ is $\widehat{\mathbf F}_i=-\sigma\,\partial u_g/\partial\mathbf x_i$. The energy offset contributes no force. On the fixed input graph the edge displacements remain functions of position, so moving an atom affects interactions wherever it occurs as a source or destination.

For Graph, write $X_r$ for rank $r$'s local copy of the positions in a microbatch. Figure~\ref{fig:attention-force-operators}(c,d) follows the same atom $i$ through a reciprocal edge pair. Its position enters the edge $k\to i$ on rank 0 and the edge $i\to k$ on rank 1. To differentiate one copy of the energy, we seed each replicated normalized energy with $1/P$. The backward sums then carry a unit seed in total. Summing the partial position derivatives over the coordinate copies gives the force in physical units,
\begin{equation}
 \widehat{\mathbf F}=-\sigma\sum_{r=1}^{P}
 \left.\frac{\partial U}{\partial X_r}\right|_{X_1=\cdots=X_P=X},
 \quad U=\sum_{g\in\mathcal G_{\rm micro}}u_g .
 \label{eq:method-forces}
\end{equation}
Here $U$ is one copy of the summed microbatch energy. Since structures have disjoint coordinates, differentiating the sum gives a separate force for every atom. A coordinate receives contributions wherever an interaction uses it. Its derivative can therefore span several owners even when just one owner supplies its scalar readout in Eq.~\eqref{eq:method-readout}. The $1/P$ seed counts the replicated energy once. The $P/B$ weight in Eq.~\eqref{eq:method-ddp} weights disjoint structures in the DDP loss.

For a conformation with reference energy $E_g$, forces $\mathbf F_i$ and $n_g$ atoms, the implemented objective is
\begin{equation}
 \ell_g=\frac{|\widehat E_g-E_g|}{\sigma}
 +\frac{\lambda_F}{n_g\sigma}\sum_{i\in V_g}
 \lVert\widehat{\mathbf F}_i-\mathbf F_i\rVert_2 ,
 \label{eq:method-force-loss}
\end{equation}
with $\lambda_F=80$ for aspirin. As in SchNetPack~2.0~\cite{schnetpack}, the position derivative of a scalar energy gives the force. Training retains its derivative graph so that the force error can propagate to the parameters through a mixed position--parameter derivative. Evaluation needs only the position derivative. We report the mean absolute error over the three Cartesian components of each real atom in physical units. The training objective in Eq.~\eqref{eq:method-force-loss} uses the Euclidean norm within each atom.

\subsection{Edge storage and feature communication}
\label{sec:method-cost}
At fixed model width, each rank's edge activations scale with the sum of the incoming degrees of its owned atoms. In a microbatch with $N$ atoms, rank $r$ constructs radial features, spherical harmonics, logits and equivariant values for $|E_r|$ edges. The largest local edge set determines the heaviest edge workload. Fully sharded data parallelism partitions parameters, gradients and optimizer state~\cite{fsdp}. Graph replicates the parameters and optimizer state, and keeps coordinates, graph indices and assembled atom features on every rank. These replicated tensors also contribute to peak allocation.

Table~\ref{tab:method-payload} counts the values supplied by each rank to the forward sums of one Graph microbatch. If $d_k$ is the scalar width of one atom row at depth $k$, a masked feature buffer still contains $N d_k$ entries. An $L_b$-block model assembles one embedding and $L_b$ block outputs. With $b$ structures, its logical payload for these sums and the scalar readout, in elements per rank, is
\begin{equation}
 Q_{\rm fwd}=N\sum_{k=0}^{L_b}d_k+b .
 \label{eq:method-payload}
\end{equation}
Equation~\eqref{eq:method-payload} counts the forward feature and readout operands. Link traffic also depends on the collective schedule and interconnect topology~\cite{taccl}. Ownership metadata, backward communication and parameter-gradient synchronization incur separate costs. MD17 adds a sum of $N\!\times\!3$ coordinate derivatives to construct forces. DDP exchanges no atom features and can have a much smaller local microbatch, down to one conformation per rank. We therefore measure step time alongside peak memory at a fixed global update. Appendix~\ref{app:method} derives the adjoint of the feature sum and works out the tensor sizes on a periodic batch.

\begin{table}[tb]
\centering
\caption{Graph-mode sums for one microbatch. Sizes count scalar entries per rank, including zeroed rows. The last row is needed for a force output and is additional to Eq.~\eqref{eq:method-payload}.}
\label{tab:method-payload}
\small\setlength{\tabcolsep}{4pt}
\begin{tabular}{@{}lcc@{}}
\toprule
Quantity assembled & Entries & Frequency \\
\midrule
Input atom features & $N d_0$ & Once \\
Updated atom features & $N d_k$ & Each block $k$ \\
Structure scalars & $b$ & Once \\
Position derivatives & $3N$ & Force tasks \\
\bottomrule
\end{tabular}
\end{table}

\section{Experiments}
\label{sec:experiments}
We measure the time to reach a given OC20 validation error with one GPU, whole-structure DDP, and graph parallelism. With the same FP32 Equiformer we then grow one connected structure to its memory limit and measure strong scaling on a fixed batch of independent structures. The QM9 and MD17 runs compare the cost and accuracy of these placements for molecular polarizability and energy-derived forces.

\subsection{Matched optimizer updates}
\label{sec:exp-protocol}
We compare one optimizer update on the same ordered batch of real structures. A DDP worker sees a subset of that batch, while a Graph worker evaluates the incoming edges of its own atoms in every structure. Table~\ref{tab:exp-design} fixes the number of structures and updates and gives the microbatch size used by each mode.

We report each target in its physical units, following Equiformer~\cite{equiformer}, and pair prediction errors with training cost, as in EquiformerV2~\cite{equiformerv2}. Following EquiformerV3's distinction between changes to software and to attention~\cite{equiformerv3}, we use the original Equiformer backbone for every predictive result.

\begin{table*}[htbp]
\centering
\caption{Training budgets and batch decomposition. The observed window is shared by all three modes. Microbatch entries give the maximum number of structures per rank, in Single/DDP/Graph order. The next column gives the actual number of forward passes per rank for a full global batch.}
\label{tab:exp-design}
\small\setlength{\tabcolsep}{5pt}
\begin{tabular}{@{}lrrrrrrr@{}}
\toprule
& Training & Global & Microbatch & Forwards & Updates & Observed / & Matched \\
Task & structures & batch & caps & per rank & per epoch & planned epochs & updates \\
\midrule
OC20 IS2RE & 100,000 & 32 & 2/2/16 & 16/2/2 & 3,125 & 20/20 & 62,500 \\
QM9 $\alpha$ & 110,000 & 128 & 32/32/32 & 4/1/4 & 860 & 48/300 & 41,280 \\
MD17 aspirin & 950 & 8 & 8/8/8 & 1/1/1 & 119 & 250/1,500 & 29,750 \\
\bottomrule
\end{tabular}
\end{table*}

\paragraph{Model and hardware.}
Single uses one GPU. On eight GPUs, DDP distributes whole structures and Graph partitions each structure by destination atom. Section~\ref{sec:capacity-scaling} varies graph size and GPU count in separate benchmarks. All three modes run the original six-block Equiformer~\cite{equiformer}, with 9,123,331 trainable parameters for OC20, 3,531,715 for QM9, and 3,496,001 for MD17. We use GeForce RTX 4090s with PyTorch 2.4.0 and CUDA 11.8. OC20 runs in FP32. Both molecular tasks use FP64 with TF32 disabled for numerical checks and dataset training. Speed ratios compare modes within the same task and precision.

\paragraph{Batch identity.}
A permutation indexed by seed and epoch defines the global sample order. Each DDP rank receives a strided slice. Each Graph rank receives the same structures. The optimizer and learning-rate schedule advance once after all microbatches. The last QM9 update in an epoch contains 48 molecules, six per DDP rank. The last MD17 update has six conformations on eight ranks. Two padded entries keep all ranks in synchronization and contribute zero weight to the loss and metrics. The same counting rule gives each of the 50 validation conformations unit weight.

\paragraph{Stochastic operations.}
Each mode uses seed 42. On OC20 and QM9, the sample, edge ordinal, head, block and epoch determine the attention-dropout mask, so moving an edge between ranks or microbatches preserves its mask. MD17 uses no attention dropout. The molecular runs also have the same initial parameter digest and use destination-ordered segment reductions.

\paragraph{Measuring cost.}
For mode $m$ and epoch $e$, $t_{m,e}$ is the longest training time across ranks through the final device synchronization, and $n_e$ counts real training structures. On OC20 we report the median throughput $q_m=\mathrm{median}_e(n_e/t_{m,e})$ and speedup $q_m/q_{\mathrm{single}}$. For the molecular tasks we compare total training times over the common window using $\sum_e t_{\mathrm{single},e}/\sum_e t_{m,e}$. GPU-hours count elapsed training time times the number of allocated devices, including time when a device is idle. We report validation and full-stage times separately when recorded.

\paragraph{Measuring memory and accuracy.}
For each epoch we take the highest training peak across ranks, then report the median and maximum of those peaks over the stated window. Allocated memory counts live tensor allocations. Reserved memory also includes blocks the allocator holds for reuse. We evaluate accuracy at epoch boundaries with dropout off. Each trajectory follows a single training seed. The epochs and validation splits are repeated observations of that run. Molecular timing and validation curves use the common windows in Table~\ref{tab:exp-design}. Held-out MAEs use validation-selected checkpoints from the full schedules (Table~\ref{tab:final-molecular}).

\subsection{OC20 training time and checkpoint accuracy}
\label{sec:oc20-results}
In initial-structure-to-relaxed-energy prediction (IS2RE), the input is the initial geometry of an adsorbate on a catalyst slab and the target is the relaxed energy~\cite{oc20}. We use the official 100k training split with initial coordinates, atom identities, site tags and periodic edges within 5~\AA. Following Equiformer~\cite{equiformer}, we report mean absolute energy error (MAE) and energy within threshold (EwT). EwT counts the percentage of structures whose absolute error is strictly below 0.02~eV.

\begin{figure*}[t!]
\centering
\includegraphics[width=\linewidth]{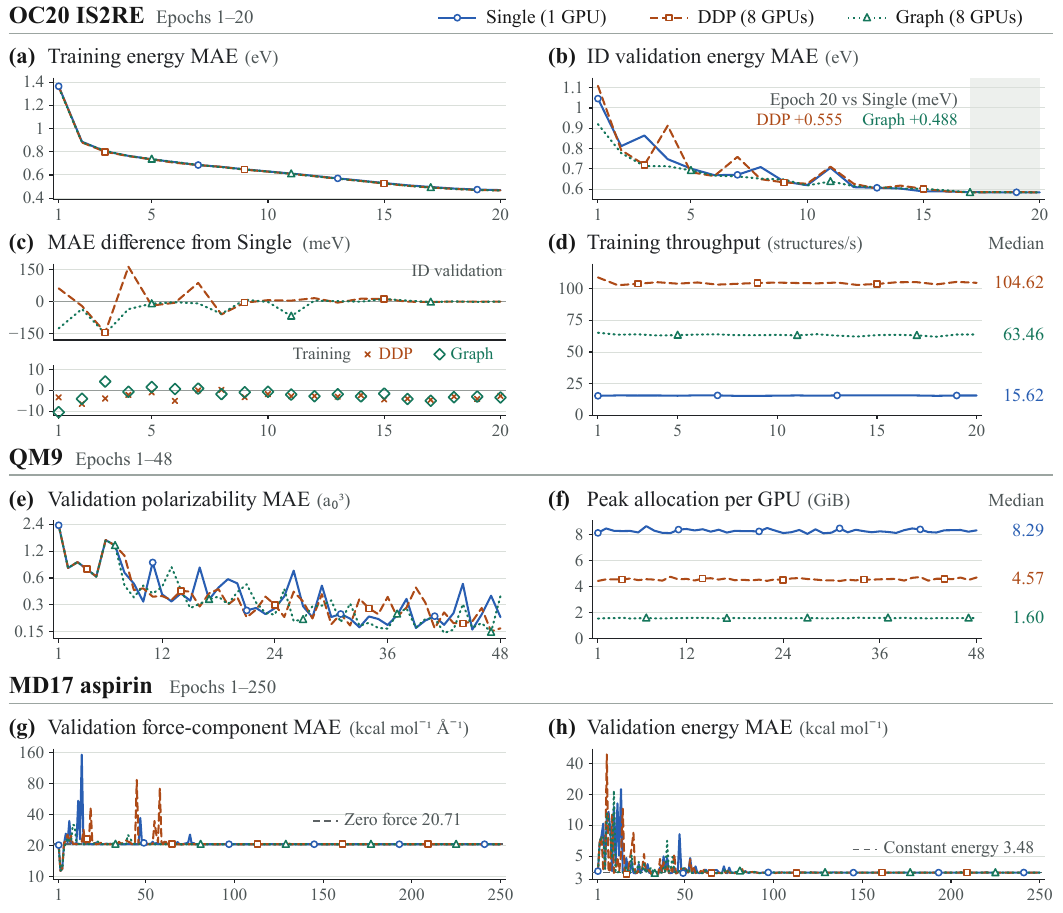}
\caption{\textbf{OC20 validation errors converge while throughput stays distinct.} Each trace shows one run at matched epochs. (a) Training MAE falls throughout. (b) Both parallel runs finish within 0.6~meV of Single on ID validation. Shading marks epochs 17--20. (c) Validation and training gaps subtract Single at each epoch and use separate vertical scales. (d,f) Labels give medians across epochs. (e,g,h) MAE axes are logarithmic. Dashed references in (g,h) show the zero-force and constant-energy baselines.}
\label{fig:trajectories}
\end{figure*}

\paragraph{Elapsed time and device use.}
DDP processes 104.62 structures/s at the median epoch, compared with 15.62 for Single, a $6.70\times$ increase (Table~\ref{tab:oc-cost}). Each mode processes two million training examples over 20 epochs. DDP completes the updates in 5.31 training hours and Single in 35.70. Their respective costs are 42.50 and 35.70 GPU-hours. Using eight GPUs saves roughly 30 elapsed hours at a cost of 6.8 additional GPU-hours. Including startup, validation and export, the recorded stage times are 6.08 hours for DDP and 40.20 for Single.

\begin{table*}[t!]
\centering
\caption{Cost of the complete OC20 schedule. Rate gives median training throughput in structures per second. Speed is relative to Single. Stage hours also include startup, validation and export. Memory is per GPU in GiB. Maximum gives the peak across all 20 epochs.}
\label{tab:oc-cost}
\small\setlength{\tabcolsep}{5pt}
\begin{tabular}{@{}lrrrrrrrr@{}}
\toprule
& & & & \multicolumn{3}{c}{Hours} & \multicolumn{2}{c}{Peak allocation} \\
\cmidrule(lr){5-7}\cmidrule(l){8-9}
Mode & GPUs & Rate $\uparrow$ & Speed & Train & Train GPU-h & Stage & Median & Maximum \\
\midrule
Single & 1 & 15.62 & 1.00 & 35.70 & 35.70 & 40.20 & 4.64 & 5.35 \\
DDP & 8 & 104.62 & 6.70 & 5.31 & 42.50 & 6.08 & 4.57 & 5.60 \\
Graph & 8 & 63.46 & 4.06 & 8.75 & 70.01 & 10.49 & 2.37 & 2.66
\\
\bottomrule
\end{tabular}
\end{table*}

Graph processes 63.46 structures/s with a median peak of 2.37~GiB per GPU, compared with DDP's 4.57~GiB. Across the full 20 epochs, their largest peaks are 2.66 and 5.60~GiB, respectively. Graph uses a microbatch cap of 16 structures, compared with two for Single and DDP. Its measured time includes constructing the ownership map, evaluating its assigned edges, and exchanging full atom feature matrices.

\paragraph{Accuracy at matched updates.}
The three training MAEs follow similar paths, ending at 0.4695~eV for Single, 0.4668~eV for DDP and 0.4660~eV for Graph at epoch 20 (Fig.~\ref{fig:trajectories}(a)). ID validation errors separate earlier in training. Panel~(c) pairs them with Single at the same epoch, or equivalently after the same number of updates, since each mode takes 3,125 steps on the same 100k structures per epoch. DDP has the highest throughput throughout (panel~(d)).

The shaded interval in panel~(b) covers epochs 17--20. Every DDP point in this interval is within 0.93~meV of Single and every Graph point within 1.45~meV. At epoch 20, the two parallel modes differ from Single by $+0.555$ and $+0.488$~meV. Selecting the lowest ID MAE separately in each run gives 0.583797~eV for Single, 0.584352~eV for DDP and 0.583871~eV for Graph, a maximum spread of 0.555~meV. Table~\ref{tab:oc-ledger} gives the complete paired record. Appendix~\ref{app:oc-persistence} identifies when each mode first enters and stays within a specified ID MAE gap.

\paragraph{Training time to an accuracy threshold.}
Table~\ref{tab:oc-crossings} gives accumulated training time through the first epoch below each of four ID MAE thresholds. We identify these crossings on the recorded trajectories after training. Checkpoint selection uses minimum ID MAE. Single first passes 0.600~eV at epoch 15, and DDP and Graph first pass it at epoch 16. DDP reaches that threshold in 4.25 training hours, compared with 26.79 for Single. DDP and Graph reach 0.585~eV at the same epoch, taking 4.52 and 7.43 hours for equal sample exposure.

\begin{table}[t!]
\centering
\caption{First recorded ID MAE strictly below each threshold. Hours count training through that epoch, excluding validation. No between-epoch estimates are used.}
\label{tab:oc-crossings}
\small\setlength{\tabcolsep}{3.0pt}
\begin{tabular}{@{}lrrrrrr@{}}
\toprule
& \multicolumn{2}{c}{Single} & \multicolumn{2}{c}{DDP} & \multicolumn{2}{c}{Graph} \\
\cmidrule(lr){2-3}\cmidrule(lr){4-5}\cmidrule(l){6-7}
eV & Epoch & Hours & Epoch & Hours & Epoch & Hours \\
\midrule
0.700 & 6 & 10.71 & 5 & 1.32 & 5 & 2.17 \\
0.650 & 9 & 16.10 & 8 & 2.12 & 9 & 3.92 \\
0.600 & 15 & 26.79 & 16 & 4.25 & 16 & 6.99 \\
0.585 & 18 & 32.14 & 17 & 4.52 & 17 & 7.43
\\
\bottomrule
\end{tabular}
\end{table}

\paragraph{Transfer to unseen adsorbates and catalysts.}
For each mode we select the checkpoint with the lowest ID validation MAE and evaluate it on four validation splits without retuning. Single and DDP select epoch 20, and Graph selects epoch 17. Figure~\ref{fig:trajectories}(b) uses the ID errors recorded at each epoch during training. Table~\ref{tab:oc-val}(b) gives the separate four-split evaluation of the three selected checkpoints.

\begin{table*}[t!]
\centering
\caption{\textbf{From checkpoint selection to OC20 transfer.} (a) Hits count ID predictions within 0.02~eV among 24,943 structures. $\Delta$MAE subtracts each run's minimum ID MAE from its MAE at maximum EwT. (b) We evaluate each run's minimum-MAE checkpoint on all four splits. Spread is the range across modes within a split. The macro average weights splits equally.}
\label{tab:oc-val}
\small\setlength{\tabcolsep}{3pt}
\begin{tabular*}{\linewidth}{@{\extracolsep{\fill}}lrrrrrr@{}}
\toprule
\multicolumn{7}{@{}l}{\textbf{(a) ID checkpoint selection}} \\
& \multicolumn{2}{c}{Minimum MAE} & \multicolumn{3}{c}{Maximum EwT} & $\Delta$MAE \\
\cmidrule(lr){2-3}\cmidrule(lr){4-6}
Mode & Epoch & Hits & Epoch & Hits & MAE (eV) & (meV) \\
\midrule
Single & 20 & 945 & 18 & 954 & 0.584294 & 0.497 \\
DDP & 20 & 933 & 18 & 954 & 0.585150 & 0.798 \\
Graph & 17 & 939 & 18 & 984 & 0.585731 & 1.860
\\
\end{tabular*}\par\smallskip
\begin{tabular*}{\linewidth}{@{\extracolsep{\fill}}lrrrrrrrr@{}}
\toprule
\multicolumn{9}{@{}l}{\textbf{(b) Validation at the minimum-MAE checkpoint}} \\
& & \multicolumn{3}{c}{Energy MAE (eV) $\downarrow$} & \multicolumn{3}{c}{EwT (\%) $\uparrow$} & Spread \\
\cmidrule(lr){3-5}\cmidrule(lr){6-8}
Validation split & Count & Single & DDP & Graph & Single & DDP & Graph & (meV) \\
\midrule
ID & 24,943 & 0.583797 & 0.584352 & 0.583871 & 3.79 & 3.74 & 3.76 & 0.56 \\
Unseen adsorbate & 24,961 & 0.664280 & 0.667419 & 0.667800 & 2.70 & 2.61 & 2.48 & 3.52 \\
Unseen catalyst & 24,963 & 0.566768 & 0.567860 & 0.567640 & 4.01 & 3.80 & 3.90 & 1.09 \\
Both unseen & 24,987 & 0.585530 & 0.589297 & 0.591617 & 2.97 & 2.74 & 2.89 & 6.09 \\
Macro average & \textemdash & 0.600094 & 0.602232 & 0.602732 & 3.37 & 3.22 & 3.26 & \textemdash
\\
\bottomrule
\end{tabular*}
\end{table*}

The three reevaluated checkpoints span 0.56~meV on ID. In all three modes the highest mean error occurs on unseen adsorbates. The widest spread between modes, 6.09~meV, occurs when both the adsorbate and catalyst are unseen. On ID, 3.74--3.79\% of structures have an individual error below 20~meV. EwT counts these structures directly.

\paragraph{Checkpoint selection by hit count.}
All three modes place the most ID predictions within 20~meV at epoch 18 (Table~\ref{tab:oc-val}a). For Graph, that checkpoint has 984 hits, 45 more than its MAE-selected checkpoint, and a mean error higher by 1.860~meV. Single and DDP each have 954 hits at epoch 18 and different mean errors. EwT assigns the same weight to any two hits, regardless of the error within the band. The four-split comparison uses the MAE-selected checkpoints.

\subsection{Single-graph capacity and strong scaling}
\label{sec:capacity-scaling}
On the standard OC20 schedule, DDP distributes independent structures across GPUs. Sharing the edges of one connected adsorbate--slab graph also exposes parallel work when the global batch contains a single example. We measure the memory limit in the latter setting and strong scaling on a fixed batch of independent structures, using the same six-block FP32 Equiformer.

\begin{figure*}[t!]
\centering
\includegraphics[width=\linewidth]{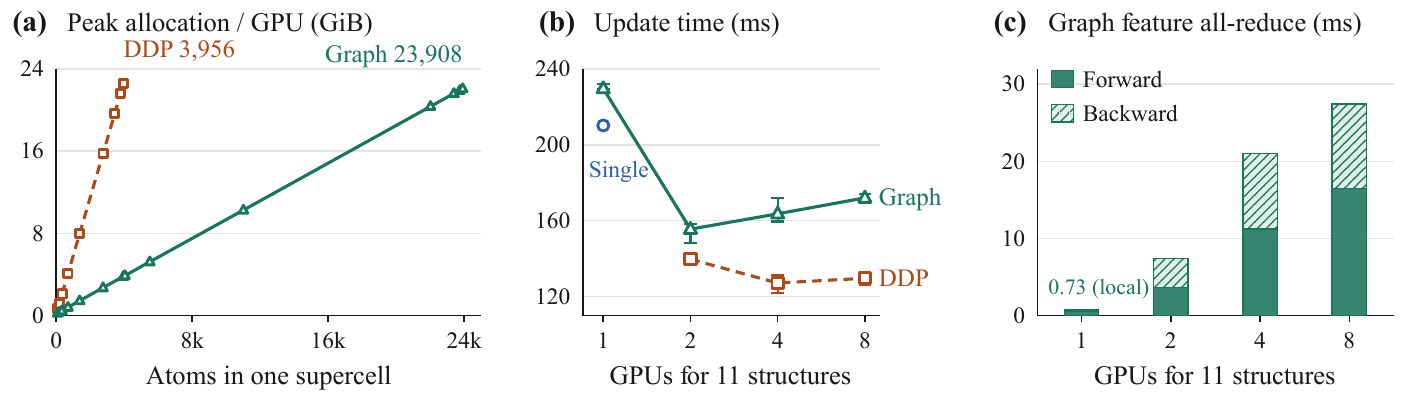}
\caption{\textbf{Splitting edges increases single-graph capacity, while whole structures give the shortest updates on the fixed OC20 batch.} (a) Maximum live tensor allocation on any of eight RTX~4090s over five measured updates after two warmups. Labels give independently repeated capacity limits. (b) Update time for the same 11 structures. Points give the median of three launch medians, whiskers their range. (c) For each direction, we sum Graph's node-feature all-reduce times on the slowest rank of each update and average over 18 profiled updates per GPU count. One GPU incurs local overhead.}
\label{fig:capacity-scaling}
\end{figure*}

\paragraph{One structure at the memory limit.}
We extend the first OC20 training structure along one in-plane lattice vector. Each additional unit cell contributes 86 atoms and 1,822 directed edges while preserving periodic neighbors across cell boundaries. With a local microbatch of one, each DDP rank holds the full structure. One copy contributes to the loss and the other seven carry zero weight, so both modes take one AdamW step on one distinct structure. Graph trains a supercell with 23,908 atoms and 506,516 edges, compared with 3,956 atoms and 83,812 edges for DDP (Fig.~\ref{fig:capacity-scaling}a). Adding one more cell exhausts device memory in each mode. The largest Graph step takes 1.85~s.

Across the seven supercells that fit in both modes, the largest reduction in peak allocation is 83.1\%. On that 3,956-atom input, partitioning reduces the peak from 22.54 to 3.82~GiB per GPU and step time from 738.6 to 335.9~ms. At 344 atoms, DDP takes 139.3~ms per step and Graph takes 142.7~ms. Table~\ref{tab:capacity-matched} pairs both measurements at each common size.

\paragraph{A fixed batch on more GPUs.}
We keep all 11 structures of the OC20 verification batch in each update, for a total of 1,090 atoms and 23,236 edges. DDP assigns whole structures to ranks, while Graph divides the incoming edges of every structure among them. DDP reaches its shortest median update at four GPUs (127.2~ms). Graph reaches its shortest at two (155.5~ms), after which the time spent exchanging atom features grows with the number of ranks (Fig.~\ref{fig:capacity-scaling}b,c).

On eight GPUs, mean forward edge time on the slowest rank falls from 35.00~ms with DDP to 25.82~ms with Graph. Each Graph rank also assembles all 1,090 atom rows after embedding and after each block. The seven feature sums take 16.49~ms forward and 10.93~ms backward, or 14.47\% of the 189.50~ms mean profiled step. With phase timing disabled, median updates take 129.7~ms for DDP and 172.0~ms for Graph (Table~\ref{tab:scaling-phases}).

\subsection{Peak memory and polarizability on QM9}
\label{sec:qm9-results}
For each nonperiodic QM9 molecule, Equiformer predicts the isotropic polarizability $\alpha$ in $a_0^3$ (cubic Bohr radii)~\cite{qm9}. The model uses a scalar output and a 5~\AA{} radius graph. Training molecules average 18.03 atoms and 15.58 incoming edges per atom (Table~\ref{tab:mol-splits}). A full global batch contains 128 independent molecules.

\paragraph{Peak allocation across epochs.}
Over all 48 matched epochs, Graph has the lowest peak allocation, including epochs on either side of the crossing in validation error on 10,000 molecules (Fig.~\ref{fig:trajectories}(e,f)). Its median peak is 1,633.4~MiB per GPU, compared with 4,678.6~MiB for DDP, a 65.1\% reduction (Table~\ref{tab:mol-cost}). Each DDP rank processes 16 complete molecules per forward pass. Graph processes 32 molecules per microbatch, with each rank storing edge activations for its own destination atoms.

\begin{table*}[t!]
\centering
\caption{Molecular training cost over matched epochs 1--48 for QM9 and 1--250 for MD17. Ratio divides Single training hours by mode training hours. Validation minutes are summed separately. Allocated and reserved peaks are taken over ranks before summarizing across epochs.}
\label{tab:mol-cost}
\small\setlength{\tabcolsep}{4.5pt}
\begin{tabular}{@{}llrrrrrrr@{}}
\toprule
& & \multicolumn{4}{c}{Time} & \multicolumn{3}{c}{MiB per GPU} \\
\cmidrule(lr){3-6}\cmidrule(l){7-9}
& & & & & & \multicolumn{2}{c}{Allocated peak} & Reserved peak \\
Task & Mode & Train h & Ratio & GPU-h & Val min & Median & Maximum & Median \\
\midrule
QM9 & Single & 22.93 & 1.000 & 22.93 & 40.4 & 8,486.5 & 8,868.3 & 12,806 \\
 & DDP & 3.81 & 6.013 & 30.51 & 5.6 & 4,678.6 & 4,889.0 & 10,064 \\
 & Graph & 10.54 & 2.175 & 84.31 & 19.9 & 1,633.4 & 1,675.1 & 2,082 \\
MD17 & Single & 3.59 & 1.000 & 3.59 & 3.5 & 4,513.5 & 4,579.3 & 12,668 \\
 & DDP & 3.66 & 0.982 & 29.24 & 1.0 & 744.9 & 751.9 & 2,236 \\
 & Graph & 3.78 & 0.948 & 30.27 & 1.9 & 999.7 & 1,038.3 & 2,458
\\
\bottomrule
\end{tabular}
\end{table*}

\paragraph{Throughput versus capacity.}
For the same 41,280 updates, Single takes 22.93 training hours, DDP 3.81 and Graph 10.54. Relative to Single, the speedups are $6.01\times$ for DDP and $2.18\times$ for Graph. The allocator also retains unused blocks. Including those blocks gives median peak \emph{reserved} memory of 10,064~MiB per GPU for DDP and 2,082~MiB for Graph. The 65.1\% saving above uses the smaller, live allocation in both modes.

\paragraph{Paired validation errors.}
Let $a_{m,e}$ be the validation $\alpha$ MAE for mode $m$ at epoch $e$. We compare $|a_{m,e}-a_{\mathrm{single},e}|$ with $10^{-6}+10^{-3}|a_{\mathrm{single},e}|$ in native units. Both parallel runs stay within the tolerance through epoch 7. At epoch 8, DDP first exceeds the tolerance above Single and Graph first exceeds it below Single. Each value averages errors over the validation molecules of an independently advancing run. Section~\ref{sec:exp-verification} compares individual predictions at three controlled updates.

\begin{table*}[t!]
\centering
\caption{\textbf{Fixed-budget and selected molecular validation results.} We select the lowest polarizability MAE over QM9 epochs 1--48 and the lowest joint energy--force score over MD17 epochs 1--250. The last column gives the aspirin validation errors for a constant prediction equal to the median training energy, whose force is zero.}
\label{tab:molecular-val}
\small\setlength{\tabcolsep}{3pt}
\begin{tabular*}{\linewidth}{@{\extracolsep{\fill}}llrrrr@{}}
\toprule
Checkpoint & Quantity & Single & DDP & Graph & Constant \\
\midrule
\multicolumn{6}{@{}l}{\textbf{(a) QM9} \quad Polarizability MAE in $a_0^3$} \\
Epoch 7 & $\alpha$ MAE & 1.38756 & 1.38756 & 1.38756 & \textemdash \\
Epoch 8 & $\alpha$ MAE & 0.68955 & 1.06931 & 0.49561 & \textemdash \\
Epoch 48 & $\alpha$ MAE & 0.21895 & 0.16418 & 0.37908 & \textemdash \\
Minimum MAE & Epoch & 45 & 47 & 42 & \textemdash \\
 & $\alpha$ MAE & 0.15893 & 0.15184 & 0.14572 & \textemdash
\\
\midrule
\multicolumn{6}{@{}l}{\textbf{(b) MD17 aspirin} \quad Energy in kcal/mol, component-force MAE in kcal/(mol\,\AA)} \\
Minimum joint score & Epoch & 2 & 2 & 2 & \textemdash \\
 & Energy MAE & 6.82574 & 6.82574 & 6.82574 & \textemdash \\
 & Force MAE & 11.43805 & 11.43805 & 11.43805 & \textemdash \\
Epoch 250 & Energy MAE & 3.47902 & 3.47951 & 3.47915 & 3.47741 \\
 & Force MAE & 20.70590 & 20.70592 & 20.70590 & 20.70590
\\
\bottomrule
\end{tabular*}
\end{table*}

DDP has the lowest validation MAE at epoch 48. Graph attains the lowest individual MAE anywhere in the common window at epoch 42 (Table~\ref{tab:molecular-val}a). We use these 48 epochs to compare resource use. For the polarizability test in Table~\ref{tab:final-molecular}, each mode selects its checkpoint over all 300 epochs.

\subsection{Energy and force training on MD17 aspirin}
\label{sec:md17-results}
Each MD17 aspirin example contains a geometry from the trajectory, a scalar energy and Cartesian forces for all atoms~\cite{md17}. A full batch has eight conformations. DDP gives one conformation to each rank. Graph works on all eight conformations on every rank, partitions their incoming edges, and sums both the energy contributions and the coordinate derivatives across ranks.

\paragraph{One conformation per device.}
DDP has the lowest median peak at 744.9~MiB per GPU, compared with 999.7~MiB for Graph and 4,513.5~MiB for Single (Table~\ref{tab:mol-cost}). Even DDP's highest peak over the 250 epochs is below 752~MiB. All three modes take between 3.59 and 3.78 hours for 29,750 complete updates. With one device, Single uses 3.59 training GPU-hours. The eight-device costs are 29.24 GPU-hours for DDP and 30.27 for Graph.

\paragraph{What the force MAE measures.}
Training combines the normalized absolute energy error with 80 times the mean atomwise Euclidean force error. For evaluation we average the absolute error per Cartesian component. The 50 validation conformations contain $N=1{,}050$ atoms, so the denominator is $3N=3{,}150$ force components. We report energy in kcal/mol and force in kcal/(mol\,\AA). The energy error measures the predicted value and the force error measures its slope at the same geometry.

Fu et al.~\cite{forcesbench} distinguish errors on sampled configurations from the stability and observables of a simulated trajectory. The eSEN study tests energy conservation by integrating dynamics~\cite{esen}. On each held-out geometry, force MAE measures the error in the local energy slope. Section~\ref{sec:exp-verification} checks how that slope enters the parameter gradient.

\paragraph{An energy and a force reference on the same split.}
Predicting the median training energy at every geometry gives a validation energy MAE of 3.47741~kcal/mol. Its derivative vanishes, so its force MAE is the mean absolute reference component, 20.70590~kcal/(mol\,\AA). Figure~\ref{fig:trajectories}(g,h) shows these baselines alongside the 250 epoch-end observations on the same 50 validation conformations.

\paragraph{Early and late force errors.}
The best validation force MAE in each mode is 11.43805 at epoch 2, about 45\% below the zero-force error. This is also the checkpoint picked within the window by the implemented score, energy MAE plus 80 times component-force MAE, divided by the fixed training energy standard deviation. Table~\ref{tab:molecular-val}b gives its energy error alongside its force error. Thereafter the force trajectories separate, including a single-GPU excursion to 152.96 at epoch 14 and a DDP excursion to 86.72 at epoch 45 (Figure~\ref{fig:trajectories}(g)). The graph run has its largest force error, 32.15, at epoch 9.

By epoch 250 the force MAEs of Single, DDP and Graph are all within $2\times10^{-5}$~kcal/(mol\,\AA) of the zero-force MAE. The energy MAEs are within 0.003~kcal/mol of the constant-energy error. All three runs therefore reach their best validation force error early and return to the baseline error level late in the matched window. These errors average over the validation geometries. Section~\ref{sec:exp-verification} compares the forces on individual geometries at matched parameters.

\paragraph{Held-out molecular evaluation.}
On the 10,831 held-out QM9 molecules, both eight-GPU runs have lower polarizability MAE than Single in this seed (Table~\ref{tab:final-molecular}). The lowest validation $\alpha$ MAE over 300 epochs selects different checkpoints for the three modes. On MD17, the joint validation score over 1,500 epochs selects epoch 2 in all three runs. Evaluated on 210,762 held-out aspirin conformations, their energy and component-force MAEs agree to five decimal places.

\begin{table}[t!]
\centering
\caption{Held-out molecular MAE at the validation-selected epoch. Units are $a_0^3$ for polarizability $\alpha$, kcal/mol for energy $E$, and kcal/(mol\,\AA) for each Cartesian force component $F$.}
\label{tab:final-molecular}
\small\setlength{\tabcolsep}{3pt}
\begin{tabular}{@{}lrrrrr@{}}
\toprule
& \multicolumn{2}{c}{QM9} & \multicolumn{3}{c}{MD17 aspirin} \\
\cmidrule(lr){2-3}\cmidrule(l){4-6}
Mode & Epoch & $\alpha$ MAE & Epoch & $E$ MAE & $F$ MAE \\
\midrule
Single & 292 & 0.04465 & 2 & 6.80418 & 11.03169 \\
DDP & 296 & 0.04365 & 2 & 6.80418 & 11.03169 \\
Graph & 290 & 0.04353 & 2 & 6.80418 & 11.03169
\\
\bottomrule
\end{tabular}
\end{table}

\subsection{Variation across the molecular training windows}
\label{sec:window-analysis}
The QM9 validation curves cross several times, and the aspirin force errors approach the zero-force baseline late in training. We use paired epoch records to measure how long each pattern lasts.

\paragraph{Polarizability over successive 12-epoch blocks.}
We divide the 48 aligned QM9 epochs into four consecutive blocks of equal length. Within each block we take the median raw MAE per mode. We also classify every parallel observation as below, within or above the single-GPU tolerance defined in Section~\ref{sec:qm9-results}. The median assesses the level of the error across a block, whereas the counts retain pairing by epoch. Table~\ref{tab:alpha-blocks} reports both summaries of the unsmoothed observations in Figure~\ref{fig:trajectories}(e).

\begin{table*}[t!]
\centering
\caption{QM9 validation in four equal blocks. Each triplet counts the epochs below, within and above the tolerance band around Single at the same epoch. The three counts sum to 12.}
\label{tab:alpha-blocks}
\small\setlength{\tabcolsep}{7pt}
\begin{tabular}{@{}lrrrrr@{}}
\toprule
& \multicolumn{3}{c}{Median $\alpha$ MAE ($a_0^3$)} & \multicolumn{2}{c}{Paired counts} \\
\cmidrule(lr){2-4}\cmidrule(l){5-6}
Epochs & Single & DDP & Graph & DDP & Graph \\
\midrule
1--12 & 0.7658 & 0.7658 & 0.6889 & 3/7/2 & 3/7/2 \\
13--24 & 0.3395 & 0.3537 & 0.3325 & 6/0/6 & 6/0/6 \\
25--36 & 0.2213 & 0.2564 & 0.2020 & 6/0/6 & 7/0/5 \\
37--48 & 0.2276 & 0.2087 & 0.1986 & 7/0/5 & 7/0/5
\\
\bottomrule
\end{tabular}
\end{table*}

During epochs 37--48, the median Graph MAE is 0.1986~$a_0^3$, compared with 0.2087 for DDP and 0.2276 for Single. DDP has the lowest error at epoch 48 itself. Across all 48 paired epochs, DDP falls below Single outside tolerance at 22 epochs, stays within tolerance at seven, and exceeds it at 19. For Graph the respective counts are 23, seven and 18. These counts describe variation within the recorded seed.

\paragraph{Aspirin force error near the zero-force baseline.}
Let $b$ denote the measured zero-force MAE on the MD17 validation split, and let $f_e$ be the force MAE at epoch $e$. For an absolute band $\delta$, the first contact is the earliest epoch with $|f_e-b|\leq\delta$. To measure sustained proximity up to the reporting horizon $H=250$, we take
\begin{equation}
  e_{\rm stay}(\delta)=\min\{e:\max_{e\leq j\leq H}|f_j-b|\leq\delta\}.
  \label{eq:suffix}
\end{equation}
For each of three bands in physical units, we evaluate Eq.~\eqref{eq:suffix} on the recorded sequence through epoch 250. Training and checkpoint selection use the joint energy and force criterion.

\begin{table}[t!]
\centering
\caption{MD17 force MAE near the zero-force baseline. Each pair gives the first epoch in the indicated absolute band and the first epoch that stays in it through 250. Bands are in kcal/(mol\,\AA).}
\label{tab:baseline-band}
\small\setlength{\tabcolsep}{3.3pt}
\begin{tabular}{@{}lrrrrrr@{}}
\toprule
& \multicolumn{2}{c}{$0.1$} & \multicolumn{2}{c}{$0.01$} & \multicolumn{2}{c}{$0.001$} \\
\cmidrule(lr){2-3}\cmidrule(lr){4-5}\cmidrule(l){6-7}
Mode & First & Stay & First & Stay & First & Stay \\
\midrule
Single & 9 & 78 & 20 & 125 & 20 & 132 \\
DDP & 12 & 132 & 22 & 230 & 66 & 245 \\
Graph & 13 & 47 & 30 & 108 & 35 & 119
\\
\bottomrule
\end{tabular}
\end{table}

Single first comes within 0.01 of the zero-force MAE at epoch 20 and stays within that band from epoch 125 through 250 (Table~\ref{tab:baseline-band}). DDP first enters at 22 and stays from 230. For Graph the corresponding epochs are 30 and 108. In all three runs, epochs outside the band separate the first crossing from the sustained interval.

\subsection{Numerical agreement at matched updates}
\label{sec:exp-verification}
Starting from matched parameters, we compare the predictions, parameter gradients and post-AdamW parameters of each distributed mode with Single. We run the full-size models on real training structures. Consecutive updates retain the optimizer state, so the comparison also covers the parameters supplied to the next forward pass.

\paragraph{One FP32 update on periodic graphs.}
The OC20 batch contains 11 structures and 23,236 directed edges. DDP assigns unequal numbers of structures to the eight ranks, and 13,470 directed edges in Graph cross between owners. With attention dropout active, the maximum absolute output differences on the normalized model scale are $4.05\times10^{-6}$ for DDP and $4.77\times10^{-6}$ for Graph. Comparing every participating parameter gradient checks the scaling of the backward pass. We also compare the parameters after the AdamW update.

\begin{table*}[t!]
\centering
\caption{Discrepancy from Single in controlled numerical checks. Values are scaled maxima. Molecular entries give the largest over three consecutive updates. A dash indicates that the scalar task has no force output. Post-step measures the discrepancy between parameter values after AdamW.}
\label{tab:verification}
\small\setlength{\tabcolsep}{6pt}
\begin{tabular}{@{}llrrrrr@{}}
\toprule
Task & Mode & Updates & Prediction & Force & Parameter gradient & Post-step parameter \\
\midrule
OC20 & DDP & 1 & $3.03\,10^{-7}$ & \textemdash & $2.34\,10^{-6}$ & $6.54\,10^{-6}$ \\
 & Graph & 1 & $3.57\,10^{-7}$ & \textemdash & $3.83\,10^{-6}$ & $7.96\,10^{-6}$ \\
QM9 & DDP & 3 & $1.86\,10^{-15}$ & \textemdash & $7.29\,10^{-14}$ & $5.00\,10^{-13}$ \\
 & Graph & 3 & $1.37\,10^{-15}$ & \textemdash & $5.48\,10^{-14}$ & $2.16\,10^{-13}$ \\
MD17 & DDP & 3 & $2.22\,10^{-15}$ & $5.08\,10^{-15}$ & $1.69\,10^{-13}$ & $5.08\,10^{-12}$ \\
 & Graph & 3 & $4.24\,10^{-15}$ & $1.31\,10^{-14}$ & $5.27\,10^{-13}$ & $5.11\,10^{-12}$
\\
\bottomrule
\end{tabular}
\end{table*}

\paragraph{Three FP64 updates on molecular graphs.}
Successive batches contain 11, six and eight real structures. The six-structure step tests whether eight-rank DDP synchronizes when a rank has no real example. On the graph path, a small molecule can instead leave a rank with no destinations. In one QM9 microbatch, six atoms induce 30 directed edges. Six ranks each own five and two own none. Figure~\ref{fig:partition-verification} pairs those rank counts with the full-update discrepancies from Single for QM9 (a,b) and aspirin (c,d).

For each reference tensor $z$, we divide the maximum absolute discrepancy by $\max(1,\lVert z\rVert_\infty)$. Table~\ref{tab:verification} takes the largest value over parameter tensors and, for the molecular tasks, over steps. The tolerances are $10^{-10}$ for molecular predictions and forces, $10^{-8}$ for gradients and $10^{-9}$ for post-step parameters. Both distributed modes meet them on all three updates. On aspirin's third update, the largest scaled force error for Graph is $1.31\times10^{-14}$. After AdamW its largest parameter error is $5.11\times10^{-12}$.

Pooling all parameter gradients on this step gives relative $\ell_2$ differences from Single of $3.04\times10^{-14}$ for Graph and $1.93\times10^{-14}$ for DDP (Table~\ref{tab:grad-trace}).

\paragraph{An independent derivative check.}
The molecular verification also reconstructs the native 5~\AA{} radius graph on two structures and compares the native backbone to the prepared-input path in evaluation mode. The directed edge sets match on both tasks. For aspirin the energy difference is zero at the recorded precision, and the largest force component difference is $1.11\times10^{-15}$ in normalized units. Holding topology fixed, a central difference of scalar energy at a displacement of $10^{-5}$~\AA{} agrees with the analytic force on one Cartesian coordinate to $4.26\times10^{-10}$ in those units. This tests the negative sign and the local derivative separately from the multi-rank parameter check.

\paragraph{Update agreement and validation trajectories.}
At matched initial parameters the tensor comparisons measure the effect of distributed execution. Over a training schedule, each run advances its own parameters. On OC20, DDP's largest early ID MAE gap from Single is 164.67~meV. The three independently selected checkpoints span 0.56~meV. For both scalar tasks DDP completes the training window fastest and Graph has the lowest per-device allocation. On aspirin, where a full batch assigns one conformation per DDP rank, DDP has the lowest allocation.

\section{Conclusion}
Equiformer's attention and force calculations distribute differently. A destination owner has every edge in its softmax and can finish both residual paths before sharing atom features. The force on an atom draws on every owner that used its position. A differentiable sum brings those contributions together for force training. On the OC20 schedule of independent structures, eight-GPU DDP reaches an in-distribution MAE below 0.600~eV in 4.25 training hours. When the update contains one connected supercell, the same eight GPUs reduce peak memory per device by up to 83.1\% by sharing its edges. At DDP's capacity limit this placement cuts step time by 55\% and leaves enough memory to extend the structure to 23,908 atoms.

\bibliographystyle{fcs}
\bibliography{ref}
\appendix
\section{Experimental data and reproducibility}
\label{app:measurements}
\subsection{Atomic graphs and training settings}
\label{app:settings}
Table~\ref{tab:mol-splits} gives the structure, atom and directed-edge counts of the prepared molecular splits. QM9 uses the saved partition. We key dropout by the original record identifier even when filtering changes a molecule's dataset index. MD17 uses the saved split of a single aspirin trajectory, with 950 training and 50 validation conformations. The 3,150 validation force components are grouped within these 50 geometries.

\begin{table}[!htbp]
\centering
\caption{Geometry of the prepared molecular splits. $G$, $N$ and $E$ count structures, atoms and directed radius edges. The final columns give atoms per structure and incoming edges per atom. Held-out prediction errors appear in Table~\ref{tab:final-molecular}.}
\label{tab:mol-splits}
\small\setlength{\tabcolsep}{3pt}
\begin{tabular}{@{}llrrrrr@{}}
\toprule
Task & Split & $G$ & $N$ & $E$ & $N/G$ & $E/N$ \\
\midrule
QM9 & Train & 110,000 & 1,983,731 & 30,902,892 & 18.03 & 15.58 \\
 & Val & 10,000 & 180,428 & 2,811,672 & 18.04 & 15.58 \\
 & Test & 10,831 & 195,051 & 3,036,682 & 18.01 & 15.57 \\
MD17 & Train & 950 & 19,950 & 287,224 & 21.00 & 14.40 \\
 & Val & 50 & 1,050 & 15,250 & 21.00 & 14.52 \\
 & Test & 210,762 & 4,426,002 & 63,678,594 & 21.00 & 14.39
\\
\bottomrule
\end{tabular}
\end{table}

\paragraph{Optimization and label normalization.}
OC20 uses a warmup and cosine schedule indexed by optimizer step (Table~\ref{tab:configs}). Molecular learning rates change at epoch boundaries over the full training schedule. For a molecular label $y$ the model fits $(y-\mu)/\sigma$, using the training mean and unbiased standard deviation. A normalized MD17 output $u$ gives physical energy $\sigma u+\mu$ and force $-\sigma\,\partial u/\partial\mathbf{x}$. All execution modes use the same $\mu$ and $\sigma$. The offset shifts the energy and drops out on differentiation.

\begin{table}[!htbp]
\centering
\caption{Task-specific settings, common to Single, DDP and Graph within each column. Target means and standard deviations use the units of their corresponding scalar labels.}
\label{tab:configs}
\small\setlength{\tabcolsep}{3pt}
\begin{tabular}{@{}lrrr@{}}
\toprule
Setting & OC20 & QM9 & MD17 \\
\midrule
Attention blocks & 6 & 6 & 6 \\
Highest node degree $\ell$ & 1 & 2 & 2 \\
Radial bases & 128 & 128 & 32 \\
Radius (\AA) & 5 & 5 & 5 \\
Attention dropout & 0.2 & 0.2 & 0 \\
Precision & FP32 & FP64 & FP64 \\
Peak learning rate & $2\,10^{-4}$ & $5\,10^{-4}$ & $5\,10^{-4}$ \\
Warmup epochs & 2 & 5 & 10 \\
Weight decay & $10^{-3}$ & $5\,10^{-3}$ & $10^{-6}$ \\
AdamW $\epsilon$ & $10^{-6}$ & $10^{-8}$ & $10^{-8}$ \\
Target $\mu$ & $-1.526$ & 75.281 & $-406737.554$ \\
Target $\sigma$ & 2.279 & 8.178 & 5.994 \\
\bottomrule
\end{tabular}
\end{table}

\paragraph{A controlled precision measurement.}
For each molecular task we run the same eight structures at two precisions on one GPU (Table~\ref{tab:precision}). The inputs are already on the device. After two warmups, we time three updates including the forward pass, backward pass and optimizer step. On QM9 the FP64 and FP32 peaks are 2,079.0 and 1,059.9~MiB. On MD17 they are 4,393.8 and 2,236.0~MiB. FP64 has the shorter measured step on these fixed batches. The full-epoch timings in Table~\ref{tab:mol-cost} also include loading data, varying the graph sizes and accumulating microbatches.

\begin{table}[!htbp]
\centering
\caption{Single-GPU precision on one eight-structure microbatch per task. Time per step, structures per second and peak allocated MiB cover three timed updates after two warmups. Each precision reuses the same structures.}
\label{tab:precision}
\small\setlength{\tabcolsep}{3pt}
\begin{tabular}{@{}llrrrrr@{}}
\toprule
Task & Type & Atoms & Edges & s/step & Str./s & MiB \\
\midrule
QM9 & FP32 & 149 & 2,522 & 0.550 & 14.54 & 1,059.9 \\
 & FP64 & 149 & 2,522 & 0.421 & 19.00 & 2,079.0 \\
MD17 & FP32 & 168 & 2,408 & 1.111 & 7.20 & 2,236.0 \\
 & FP64 & 168 & 2,408 & 0.643 & 12.45 & 4,393.8
\\
\bottomrule
\end{tabular}
\end{table}

\subsection{Atom and edge ownership on the verification batches}
\label{app:ownership}
Every rank owns atoms from all 11 structures in the OC20 verification batch (Table~\ref{tab:owners}). Across ranks the assignments total 1,090 atoms and 23,236 directed edges. The most heavily loaded rank has 3,050 edges and the lightest 2,746, compared with an equal share of 2,904.5. Splitting each structure preserves edges whose source and destination have different owners.

\begin{table}[!htbp]
\centering
\caption{Ownership on the 11-structure OC20 verification batch. Coverage counts the structures represented by at least one destination on that rank. The rows partition atoms and directed edges exactly once.}
\label{tab:owners}
\small\setlength{\tabcolsep}{3pt}
\begin{tabular}{@{}rrrrrr@{}}
\toprule
Rank & Atoms & Edges & Atom \% & Edge \% & Coverage \\
\midrule
0 & 136 & 2,885 & 12.48 & 12.42 & 11 \\
1 & 137 & 2,870 & 12.57 & 12.35 & 11 \\
2 & 139 & 3,050 & 12.75 & 13.13 & 11 \\
3 & 134 & 2,746 & 12.29 & 11.82 & 11 \\
4 & 137 & 2,987 & 12.57 & 12.86 & 11 \\
5 & 135 & 2,848 & 12.39 & 12.26 & 11 \\
6 & 138 & 2,966 & 12.66 & 12.76 & 11 \\
7 & 134 & 2,884 & 12.29 & 12.41 & 11
\\
\bottomrule
\end{tabular}
\end{table}

Across the 11 structures, 58.0\% of directed edges cross an ownership boundary. A destination reads the feature of a remote source from the same assembled matrix as a local one. At a block boundary, each rank contributes a dense, masked atom-feature matrix to the collective. Its size follows the total atom count and feature width. Table~\ref{tab:scaling-phases} reports the measured time for these exchanges.

Figure~\ref{fig:partition-verification}(a,c) gives the corresponding counts for QM9 and aspirin. A molecular update can contain several microbatches. The counts refer to its last microbatch. Panels~(b,d) measure agreement over the entire update.

\subsection{OC20 paired epoch record}
\label{app:oc-record}
Table~\ref{tab:oc-ledger} pairs the OC20 runs at each epoch. We compute signed differences in meV against Single before rounding the error columns in eV. Training MAE aggregates predictions made as the optimizer advances, with attention dropout active. Validation MAE evaluates one frozen parameter state at the end of that epoch, with dropout off.

\begin{table*}[!tp]
\centering
\caption{All 20 trained OC20 epochs. The last four columns give the training and ID validation differences plotted in Figure~\ref{fig:trajectories}(c). Each difference subtracts Single at the same epoch, before rounding.}
\label{tab:oc-ledger}
\small\setlength{\tabcolsep}{3.2pt}
\begin{tabular}{@{}rrrrrrrrrrrr@{}}
\toprule
& & \multicolumn{3}{c}{Training (eV)} & \multicolumn{3}{c}{ID validation (eV)} & \multicolumn{2}{c}{Train $\Delta$ (meV)} & \multicolumn{2}{c}{ID $\Delta$ (meV)} \\
\cmidrule(lr){3-5}\cmidrule(lr){6-8}\cmidrule(lr){9-10}\cmidrule(l){11-12}
Epoch & Updates & Single & DDP & Graph & Single & DDP & Graph & DDP & Graph & DDP & Graph \\
\midrule
1 & 3,125 & 1.3645 & 1.3611 & 1.3540 & 1.046058 & 1.108871 & 0.920469 & -3.422 & -10.541 & +62.814 & -125.589 \\
2 & 6,250 & 0.8865 & 0.8800 & 0.8825 & 0.812001 & 0.792174 & 0.777766 & -6.515 & -4.084 & -19.827 & -34.234 \\
3 & 9,375 & 0.8038 & 0.7999 & 0.8081 & 0.864293 & 0.719333 & 0.713467 & -3.940 & +4.237 & -144.960 & -150.826 \\
4 & 12,500 & 0.7648 & 0.7626 & 0.7641 & 0.747782 & 0.912453 & 0.712993 & -2.193 & -0.717 & +164.670 & -34.790 \\
5 & 15,625 & 0.7350 & 0.7340 & 0.7366 & 0.701289 & 0.683292 & 0.692208 & -0.972 & +1.552 & -17.997 & -9.082 \\
6 & 18,750 & 0.7101 & 0.7050 & 0.7107 & 0.669088 & 0.664305 & 0.666839 & -5.078 & +0.635 & -4.784 & -2.250 \\
7 & 21,875 & 0.6855 & 0.6855 & 0.6863 & 0.670585 & 0.759110 & 0.662712 & -0.052 & +0.822 & +88.525 & -7.873 \\
8 & 25,000 & 0.6694 & 0.6696 & 0.6675 & 0.708887 & 0.649223 & 0.651765 & +0.268 & -1.835 & -59.664 & -57.122 \\
9 & 28,125 & 0.6486 & 0.6453 & 0.6477 & 0.637772 & 0.633350 & 0.647463 & -3.322 & -0.964 & -4.423 & +9.691 \\
10 & 31,250 & 0.6303 & 0.6285 & 0.6296 & 0.619362 & 0.626808 & 0.618317 & -1.834 & -0.690 & +7.447 & -1.045 \\
11 & 34,375 & 0.6120 & 0.6091 & 0.6099 & 0.705477 & 0.710703 & 0.637739 & -2.840 & -2.055 & +5.226 & -67.738 \\
12 & 37,500 & 0.5918 & 0.5890 & 0.5889 & 0.609716 & 0.626603 & 0.614943 & -2.772 & -2.836 & +16.887 & +5.227 \\
13 & 40,625 & 0.5706 & 0.5675 & 0.5687 & 0.606756 & 0.602561 & 0.609482 & -3.083 & -1.924 & -4.195 & +2.726 \\
14 & 43,750 & 0.5507 & 0.5484 & 0.5478 & 0.603122 & 0.617526 & 0.603459 & -2.326 & -2.912 & +14.404 & +0.337 \\
15 & 46,875 & 0.5301 & 0.5257 & 0.5285 & 0.588868 & 0.601750 & 0.601590 & -4.378 & -1.586 & +12.882 & +12.722 \\
16 & 50,000 & 0.5108 & 0.5068 & 0.5067 & 0.588575 & 0.588919 & 0.593948 & -4.051 & -4.183 & +0.344 & +5.373 \\
17 & 53,125 & 0.4964 & 0.4918 & 0.4914 & 0.585312 & 0.584389 & 0.583871 & -4.591 & -5.021 & -0.923 & -1.440 \\
18 & 56,250 & 0.4827 & 0.4797 & 0.4794 & 0.584294 & 0.585150 & 0.585731 & -2.963 & -3.306 & +0.856 & +1.437 \\
19 & 59,375 & 0.4740 & 0.4699 & 0.4710 & 0.584582 & 0.585293 & 0.583960 & -4.169 & -3.027 & +0.711 & -0.622 \\
20 & 62,500 & 0.4695 & 0.4668 & 0.4660 & 0.583797 & 0.584352 & 0.584285 & -2.687 & -3.440 & +0.555 & +0.488
\\
\bottomrule
\end{tabular}
\end{table*}

At epoch 0 all three initial models have an ID MAE of approximately 11.762~eV. Training throughput and training MAE begin with epoch 1, so the trained-epoch summaries and minima use epochs 1--20. Graph's signed ID difference from Single is $-150.826$~meV at epoch 3 and positive at epoch 20. Both differences pair observations at the same epoch.

\subsection{Reproducing the matched update}
\label{app:update-replay}
In Algorithm~\ref{alg:matched-update}, $B$ counts real structures in the global batch before assignment to workers. The final aspirin update contains six conformations on eight ranks. Each of six DDP ranks contributes a gradient weighted by $8/6$, and the two padded entries have zero weight. Averaging across eight ranks gives the mean over the six conformations. In Graph all ranks see all six structures, with one owner per destination atom.

\begin{paperalgorithm}[!htbp]{One matched Equiformer update}
\label{alg:matched-update}
\AlgField{Require}{Ordered batch $\mathcal G$ of $B$ real structures, execution mode, rank $r$ of $P$, microbatch cap $m$.}
\AlgField{Ensure}{Parameters and AdamW state after one global step.}
\AlgLine{Zero parameter gradients and set the scheduled learning rate.}
\AlgLine{Set $\mathcal S\gets\mathcal G$ and $w_g\gets1$ for each real $g$.}
\AlgLine{\textbf{if} mode is DDP \textbf{then}}
\AlgLine[1em]{Pad $\mathcal S$ to a multiple of $P$ with $w_g=0$ and take the rank-$r$ strided slice.}
\AlgLine{\textbf{end if}}
\AlgLine{\textbf{for each} microbatch $\mathcal C$ of $\mathcal S$ (cap $m$) \textbf{do}}
\AlgLine[1em]{\label{line:update-sync}Enable the parameter-gradient average only on the final microbatch of a distributed run.}
\AlgLine[1em]{\textbf{if} mode is Graph \textbf{then}}
\AlgLine[2em]{Take all edges entering owned atoms. Sum masked atom rows after embedding and after every block.}
\AlgLine[2em]{Pool owned atoms and sum partial structure readouts.}
\AlgLine[1em]{\textbf{else}}
\AlgLine[2em]{Evaluate whole structures with the same backbone.}
\AlgLine[1em]{\textbf{end if}}
\AlgLine[1em]{\textbf{if} task is MD17 \textbf{then}}
\AlgLine[2em]{\label{line:force-seed}Differentiate normalized energies w.r.t.\ positions with seed $1/P$ in Graph and $1$ otherwise. Call the local derivative $D_r$.}
\AlgLine[2em]{Set $\widehat{\mathbf F}\gets-\sigma\sum_r D_r$ in Graph and $-\sigma D_r$ otherwise. Retain the derivative graph.}
\AlgLine[1em]{\textbf{end if}}
\AlgLine[1em]{Set $L\gets B^{-1}\sum_{g\in\mathcal C} w_g\ell_g$.}
\AlgLine[1em]{\label{line:sample-scale}Multiply $L$ by $P$ in DDP. Backpropagate $L$ in all modes.}
\AlgLine{\textbf{end for}}
\AlgLine{Apply AdamW once and advance the global step.}
\end{paperalgorithm}

Line~\ref{line:update-sync} defers the parameter-gradient average until the last microbatch. Feature sums run inside each Graph microbatch whenever the next block needs source rows. The energy seed in line~\ref{line:force-seed} differentiates one replicated energy. The loss multiplier in line~\ref{line:sample-scale} gives the global sample mean under DDP's gradient average. Table~\ref{tab:verification} includes tests on uneven batches and on energy-derived forces.

\subsection{Pairing epochs and evaluating checkpoints}
\label{app:paired-replay}
Algorithm~\ref{alg:paired-evaluation} pairs epoch records at equal update counts and selects checkpoints by each task's validation criterion. On OC20 all three modes reach the same update count at every epoch. In the QM9 resource archive Single and DDP have 50 epochs and Graph has 48, giving a common window of 48. Write $a_{m,e}$ for a recorded metric of mode $m$ at epoch $e$.

\begin{paperalgorithm}[!htbp]{Pairing epochs and selecting checkpoints}
\label{alg:paired-evaluation}
\AlgField{Require}{Per-mode epoch records, common horizon $H$, split counts, training and stage clocks.}
\AlgField{Ensure}{Paired discrepancies, resource summaries and checkpoint evaluations under the task's selection rule.}
\AlgLine{Set aside epoch 0, the evaluation before training.}
\AlgLine{\textbf{for} $e=1,\ldots,H$ \textbf{do}}
\AlgLine[1em]{Require exactly one record per mode at $e$, with equal optimizer-update counts across modes.}
\AlgLine[1em]{Check the real training and validation counts against the split sizes.}
\AlgLine[1em]{\label{line:paired-gap}Record $a_{m,e}-a_{\mathrm{Single},e}$ for each parallel mode $m$, before rounding.}
\AlgLine{\textbf{end for}}
\AlgLine{For each OC20 target, sum training time through the first epoch with ID MAE below that target.}
\AlgLine{Summarize time and memory on epochs $1,\ldots,H$.}
\AlgLine{For OC20 speedup, divide the mode's median epoch rate by Single's. For QM9 and MD17, divide Single's total training time by the mode's.}
\AlgLine{\textbf{for each} execution mode \textbf{do}}
\AlgLine[1em]{\textbf{if} task is OC20 and training is complete \textbf{then}}
\AlgLine[2em]{\label{line:oc-selection}Select the epoch with minimum ID MAE and evaluate that checkpoint on all four validation splits.}
\AlgLine[1em]{\textbf{else if} task is QM9 or MD17 \textbf{then}}
\AlgLine[2em]{Report window metrics as validation results.}
\AlgLine[2em]{After the full schedule, select by validation $\alpha$ MAE (QM9) or joint energy--force score (MD17).}
\AlgLine[2em]{Enter test MAEs only after evaluating that checkpoint on the corresponding test split.}
\AlgLine[1em]{\textbf{end if}}
\AlgLine{\textbf{end for}}
\end{paperalgorithm}

Line~\ref{line:paired-gap} pairs modes at the same epoch. For the four-split evaluation, line~\ref{line:oc-selection} selects epoch 17 for Graph and epoch 20 for Single and DDP. These checkpoints minimize the ID error of their respective runs.

\subsection{Interpreting elapsed time, throughput and GPU-hours}
\label{app:clocks}
\paragraph{Observed epoch rates.}
On OC20, every one of DDP's 20 epochs exceeds 102 structures/s and Single's fastest epoch stays below 16 (Table~\ref{tab:rates}). The QM9 rate ranges also separate the three modes. On MD17 the ranges overlap, as do the rates suggested by the close elapsed training times. The endpoints in each row are the slowest and fastest observed epochs of that run.

\begin{table*}[!tp]
\centering
\caption{Within-run rate ranges and the price of parallelism. Efficiency divides the task's measured speed ratio by its GPU count. GPU cost divides the mode's total training GPU-hours by those of Single over the same window.}
\label{tab:rates}
\small\setlength{\tabcolsep}{5pt}
\begin{tabular}{@{}llrrrrrr@{}}
\toprule
& & \multicolumn{3}{c}{Structures per training second} & Epoch minutes & Efficiency & GPU cost \\
\cmidrule(lr){3-5}
Task & Mode & Minimum & Median & Maximum & Median & (\%) & (relative) \\
\midrule
OC20 & Single & 15.32 & 15.62 & 15.72 & 106.69 & 100.0 & 1.00 \\
 & DDP & 102.83 & 104.62 & 109.02 & 15.93 & 83.7 & 1.19 \\
 & Graph & 62.10 & 63.46 & 65.27 & 26.26 & 50.8 & 1.96 \\
QM9 & Single & 63.39 & 63.67 & 65.49 & 28.79 & 100.0 & 1.00 \\
 & DDP & 378.15 & 385.23 & 400.89 & 4.76 & 75.2 & 1.33 \\
 & Graph & 136.27 & 139.32 & 143.37 & 13.16 & 27.2 & 3.68 \\
MD17 & Single & 15.66 & 18.50 & 18.78 & 0.86 & 100.0 & 1.00 \\
 & DDP & 14.12 & 18.27 & 18.61 & 0.87 & 12.3 & 8.15 \\
 & Graph & 13.73 & 17.71 & 17.94 & 0.89 & 11.9 & 8.43
\\
\bottomrule
\end{tabular}
\end{table*}

Linear speedup with device count would give 100\% efficiency. For eight-GPU DDP the measured efficiency is 83.7\% on OC20 and 12.3\% on MD17. The numerator is end-to-end training speedup and includes microbatching, data preparation, arithmetic and synchronization. On QM9, DDP uses fewer GPU-hours than Graph, while Graph requires less memory per GPU.

\paragraph{OC20 stage time.}
Each timestamped OC20 stage runs through the next epoch endpoint. The first includes validation at initialization, and the last evaluates the selected checkpoint on all four validation splits. Table~\ref{tab:clocks} compares these stages with the median of epochs 2--19. Stage time in excess of the training timer includes startup, validation, checkpoint handling and export.

\begin{table}[!htbp]
\centering
\caption{OC20 stage clocks. First and last denote single stages. Middle gives the median of stages 2--19. The residual is total stage time minus training time. The final column gives training time as a share of total stage time.}
\label{tab:clocks}
\small\setlength{\tabcolsep}{4pt}
\begin{tabular}{@{}lrrrrr@{}}
\toprule
& \multicolumn{3}{c}{Stage minutes} & Residual & Training \\
\cmidrule(lr){2-4}
Mode & First & Middle & Last & (h) & (\%) \\
\midrule
Single & 129.56 & 117.57 & 158.77 & 4.49 & 88.8 \\
DDP & 18.53 & 17.90 & 23.35 & 0.76 & 87.4 \\
Graph & 33.40 & 30.60 & 45.52 & 1.74 & 83.4
\\
\bottomrule
\end{tabular}
\end{table}

For DDP the stages sum to 6.08 hours, with 5.31 hours inside the training timer. For Graph they sum to 10.49 hours, including 8.75 training hours. Graph's last stage takes 45.52 minutes compared with a 30.60-minute middle-stage median. In addition to that epoch's updates, the final-stage clock covers evaluation and export of the selected checkpoint.

\subsection{Training errors and per-update numerical checks}
\label{app:trace}
\paragraph{Aspirin force errors on training and validation conformations.}
Predicting zero force gives component MAEs of 20.82314 on the training conformations and 20.70590 on validation, in kcal/(mol\,\AA). Predicting the median training energy on both splits gives MAEs of 4.73518 and 3.47741~kcal/mol, respectively. The validation energies thus lie closer on average to the training median than the training energies themselves.

At epoch 2, when validation force MAE is lowest, Single reaches 13.25609 on training and 11.43805 on validation (Table~\ref{tab:force-training}). By epoch 250 the errors reach 20.82314 and 20.70590, matching the zero-force reference on each split to the precision shown. Both distributed runs follow the same pattern on training and validation.

\begin{table*}[htbp]
\centering
\caption{MD17 aspirin at the best validation force epoch and the last common epoch. Energy MAE is in kcal/mol and component-force MAE in kcal/(mol\,\AA). The training objective combines normalized energy and atomwise force-vector errors (Eq.~\eqref{eq:method-force-loss}).}
\label{tab:force-training}
\small\setlength{\tabcolsep}{5pt}
\begin{tabular}{@{}lrrrrrr@{}}
\toprule
& & \multicolumn{2}{c}{Training MAE} & \multicolumn{2}{c}{Validation MAE} & Train \\
\cmidrule(lr){3-4}\cmidrule(lr){5-6}
Mode & Epoch & Energy & Force & Energy & Force & objective \\
\midrule
Single & 2 & 7.00997 & 13.25609 & 6.82574 & 11.43805 & 355.87 \\
 & 250 & 4.73713 & 20.82314 & 3.47902 & 20.70590 & 557.00 \\
DDP & 2 & 7.00997 & 13.25609 & 6.82574 & 11.43805 & 355.87 \\
 & 250 & 4.73713 & 20.82503 & 3.47951 & 20.70592 & 557.04 \\
Graph & 2 & 7.00997 & 13.25609 & 6.82574 & 11.43805 & 355.87 \\
 & 250 & 4.73713 & 20.82314 & 3.47915 & 20.70590 & 557.00
\\
\bottomrule
\end{tabular}
\end{table*}

For an atom with force error $(d_x,d_y,d_z)$, the loss uses $\sqrt{d_x^2+d_y^2+d_z^2}$. The objective in Table~\ref{tab:force-training} averages this norm within each conformation, weights it by 80 and scales both terms by the training energy standard deviation. The reported force MAE instead averages the three absolute component errors. This component MAE also enters the validation score used to select a checkpoint.

\paragraph{Worst-tensor and pooled gradient errors.}
Table~\ref{tab:verification} reports the largest scaled discrepancy across parameter tensors. A small tensor can set this maximum even if it accounts for little of the total gradient norm. To measure the perturbation across all parameters, we also compute the relative $\ell_2$ difference for corresponding tensors $z_k$ and $z_k^{\rm ref}$,
\begin{equation}
 d_2=\frac{\big(\sum_k\|z_k-z_k^{\rm ref}\|_2^2\big)^{1/2}}
              {\max\!\left(10^{-30},\big(\sum_k\|z_k^{\rm ref}\|_2^2\big)^{1/2}\right)}.
\end{equation}
Here the denominator is the norm of the concatenated reference tensors, with a floor of $10^{-30}$ for a near-zero reference.

\begin{table}[tb!]
\centering
\caption{FP64 agreement with Single over consecutive updates of 11, six and eight structures. Scaled denotes the worst per-tensor scaled maximum. The relative error $d_2$ pools all tensors. We compare gradients before AdamW and parameters after each step.}
\label{tab:grad-trace}
\footnotesize\setlength{\tabcolsep}{2pt}
\begin{tabular}{@{}lrrrrr@{}}
\toprule
& & \multicolumn{2}{c}{Gradient} & \multicolumn{2}{c}{Parameters} \\
\cmidrule(lr){3-4}\cmidrule(l){5-6}
Run & Step & Scaled & $d_2$ & Scaled & $d_2$ \\
\midrule
QM9 DDP & 1 & $3.66\,10^{-15}$ & $7.09\,10^{-16}$ & $5.00\,10^{-13}$ & $4.86\,10^{-15}$ \\
 & 2 & $1.99\,10^{-14}$ & $3.76\,10^{-15}$ & $5.00\,10^{-13}$ & $6.69\,10^{-15}$ \\
 & 3 & $7.29\,10^{-14}$ & $1.16\,10^{-14}$ & $5.00\,10^{-13}$ & $8.35\,10^{-15}$ \\
QM9 Graph & 1 & $9.66\,10^{-15}$ & $8.60\,10^{-16}$ & $2.16\,10^{-13}$ & $4.51\,10^{-15}$ \\
 & 2 & $1.57\,10^{-14}$ & $4.07\,10^{-15}$ & $2.16\,10^{-13}$ & $6.74\,10^{-15}$ \\
 & 3 & $5.48\,10^{-14}$ & $8.44\,10^{-15}$ & $2.16\,10^{-13}$ & $8.62\,10^{-15}$ \\
MD17 DDP & 1 & $2.03\,10^{-15}$ & $7.61\,10^{-16}$ & $2.60\,10^{-12}$ & $8.55\,10^{-14}$ \\
 & 2 & $1.69\,10^{-13}$ & $1.17\,10^{-14}$ & $3.78\,10^{-12}$ & $1.42\,10^{-13}$ \\
 & 3 & $7.87\,10^{-14}$ & $1.00\,10^{-14}$ & $5.08\,10^{-12}$ & $1.93\,10^{-13}$ \\
MD17 Graph & 1 & $4.53\,10^{-15}$ & $9.45\,10^{-16}$ & $2.84\,10^{-12}$ & $9.57\,10^{-14}$ \\
 & 2 & $5.27\,10^{-13}$ & $2.70\,10^{-14}$ & $4.10\,10^{-12}$ & $1.53\,10^{-13}$ \\
 & 3 & $2.46\,10^{-13}$ & $3.04\,10^{-14}$ & $5.11\,10^{-12}$ & $2.04\,10^{-13}$
\\
\bottomrule
\end{tabular}
\end{table}

The three steps in Table~\ref{tab:grad-trace} form a single run. The second and third steps inherit the parameters and AdamW moments from the preceding update. On the third QM9 step the pooled gradient error is $1.16\times10^{-14}$ for DDP and $8.44\times10^{-15}$ for Graph. On MD17 the force loss also differentiates through the predicted forces. Graph's pooled gradient error on the third step is $3.04\times10^{-14}$.

\begin{figure*}[t!]
\centering
\includegraphics[width=\linewidth]{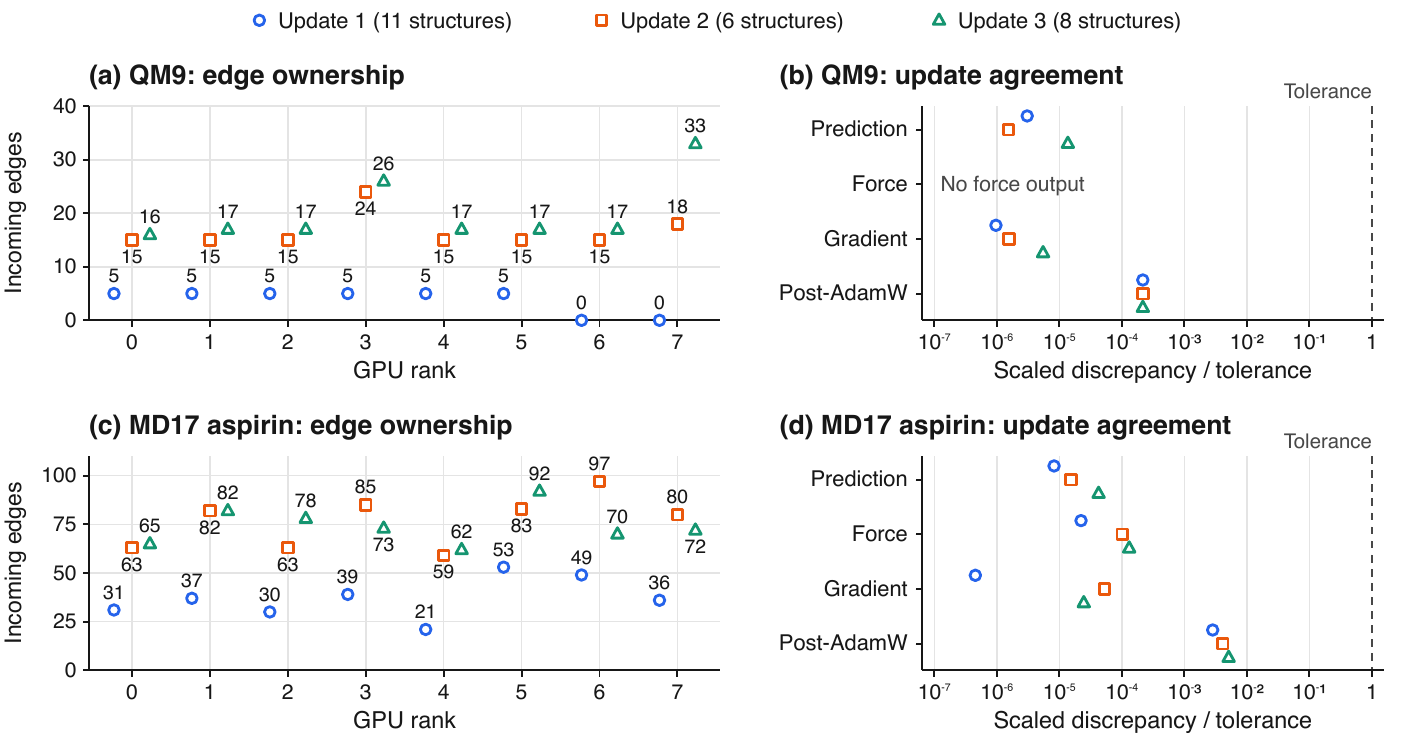}
\caption{\textbf{All six molecular updates meet the FP64 tolerances, including the update with two empty ranks.} Symbols match each eight-rank Graph update across columns. Panels (a,c) show the incoming edge count on each rank in the last microbatch. Panels (b,d) divide the full-update discrepancy from Single by the tolerance for each quantity. The dashed line marks a ratio of one. Post-AdamW compares parameters after the step. QM9 predicts a scalar polarizability.}
\label{fig:partition-verification}
\end{figure*}

\paragraph{Updates with empty or unevenly loaded ranks.}
The first QM9 update contains 11 structures. Its last microbatch has six atoms and 30 directed edges, all crossing between owners. In Figure~\ref{fig:partition-verification}(a), ranks 0 through 5 each own five incoming edges and ranks 6 and 7 own none. Both empty ranks participate in the sum that reconstructs the atom features. Across the full update, Graph's largest scaled discrepancies from Single are $3.05\times10^{-16}$ for polarizability and $9.66\times10^{-15}$ for parameter gradients. The last microbatches of the next two updates contain 17 and 19 atoms, with 128 of 132 and 154 of 160 edges crossing owners, respectively.

On aspirin, the last microbatches contain 21, 42 and 42 atoms. Of their directed edges, 260 of 296, 540 of 612 and 522 of 594 cross between owners. All eight ranks own edges on the second update, including 59 on rank 4 and 97 on rank 6 (panel~(c)). The largest scaled discrepancy on that update is $1.02\times10^{-14}$ for forces and $5.27\times10^{-13}$ for parameter gradients. The point nearest the tolerance line in panel~(d) is a post-AdamW parameter on the third update. Its scaled discrepancy of $5.11\times10^{-12}$ reaches $0.51\%$ of the $10^{-9}$ tolerance.

\subsection{Duration of OC20 validation agreement}
\label{app:oc-persistence}
Let $a_{m,e}$ be the ID MAE in eV for mode $m$ at epoch $e$. The signed gap $d_{m,e}=1000(a_{m,e}-a_{\rm Single,e})$ is in meV. Figure~\ref{fig:trajectories}(b) gives the final validation differences. Panel~(c) pairs the full series at equal update counts even when the runs reach those counts at different wall times. Crosses denote the DDP training gaps and open diamonds the Graph training gaps. Table~\ref{tab:oc-ledger} lists the paired observations.

\paragraph{First and sustained entry into an error band.}
For a band extending $b$ to either side of zero, first entry is the earliest $e$ with $|d_{m,e}|\le b$. Sustained entry is the earliest $e$ for which that inequality holds through epoch 20. Scanning backward from epoch 20 gives the start of the final uninterrupted interval. Table~\ref{tab:oc-gap-bands} reports both indices and the total number of epochs in each band for the recorded seed.

\begin{table}[!htbp]
\centering
\caption{Persistence of agreement in OC20 ID MAE over 20 trained epochs. First gives the first epoch inside the band. Stay gives the earliest epoch from which the run remains inside. Count includes every epoch inside the band.}
\label{tab:oc-gap-bands}
\small\setlength{\tabcolsep}{3.5pt}
\begin{tabular}{@{}rrrrrrr@{}}
\toprule
Band & \multicolumn{3}{c}{DDP vs.\ Single} & \multicolumn{3}{c}{Graph vs.\ Single} \\
\cmidrule(lr){2-4}\cmidrule(l){5-7}
(meV) & First & Stay & Count & First & Stay & Count \\
\midrule
1 & 16 & 16 & 5 & 14 & 19 & 3 \\
2 & 16 & 16 & 5 & 10 & 17 & 6 \\
5 & 6 & 16 & 8 & 6 & 17 & 8 \\
10 & 6 & 16 & 10 & 5 & 16 & 13 \\
20 & 2 & 9 & 15 & 5 & 12 & 14
\\
\bottomrule
\end{tabular}
\end{table}

DDP first comes within 1~meV of Single at epoch 16 and stays there through the five remaining observations. Graph enters the band at epoch 14, leaves it and returns at epochs 19 and 20. Both runs spend eight epochs within 5~meV of Single. Their uninterrupted intervals at that tolerance begin at epoch 16 for DDP and 17 for Graph. Across the 20 epochs, the largest absolute training MAE gaps are 6.515~meV for DDP and 10.541~meV for Graph. The corresponding ID validation gaps reach 164.670 and 150.826~meV.

\paragraph{Throughput and allocation across epochs.}
At OC20 epoch 4, DDP is 2.193~meV below Single in training MAE and 164.670~meV above it on ID validation. This is DDP's largest validation gap in Figure~\ref{fig:trajectories}(c). Its throughput leads at every epoch in panel~(d). Dividing each parallel rate by Single's rate at that same epoch gives $6.56$--$7.09\times$ for DDP and $3.96$--$4.25\times$ for Graph. On QM9 the persistent ordering is in memory. Relative to DDP's peak in the same epoch, Graph saves between 63.62\% (epoch 33) and 66.71\% (epoch 10). The savings span all 48 epochs in panel~(f), including those where DDP has the lower validation error in panel~(e).

\paragraph{What the sub-meV comparison measures.}
For a fixed validation split of $n$ structures, write $p_i$ and $q_i$ for predictions from two modes and $y_i$ for the shared labels. The reverse triangle inequality gives
\begin{equation}
 \left|\mathrm{MAE}(p,y)-\mathrm{MAE}(q,y)\right|
 \leq \frac{1}{n}\sum_{i=1}^n |p_i-q_i|.
\end{equation}
Figure~\ref{fig:trajectories}(c) reports the left-hand side in meV. It can vanish even when the two checkpoints give different predictions for individual structures. Section~\ref{sec:exp-verification} measures differences in the predictions themselves, using the same inputs and starting parameters in each execution mode.

\subsection{Peak allocation and time on the matched windows}
\label{app:allocation-budget}
An epoch's peak is the largest live tensor allocation on any rank during that epoch. Table~\ref{tab:budget-breaks} gives the excess of the largest peak over the median and the first epoch at which it occurs. For each memory budget, the last column identifies the fastest measured run whose maximum fits. Single uses one device and the distributed modes use eight.

\begin{table}[!htbp]
\centering
\caption{\textbf{Peak allocation across matched epochs.} We round the peak up to whole MiB and calculate excess above the median from unrounded allocations. Epoch gives the first maximum, h gives training hours and Fastest compares measured runs at or below that peak.}
\label{tab:budget-breaks}
\footnotesize\setlength{\tabcolsep}{3pt}
\begin{tabular}{@{}llrrrrl@{}}
\toprule
Task & Mode & Peak & Excess & Epoch & Train & Fastest \\
& & (MiB) & (\%) & & (h) & \\
\midrule
OC20 & Graph & 2,723 & 12.04 & 1 & 8.75 & Graph \\
 & Single & 5,483 & 15.36 & 18 & 35.70 & Graph \\
 & DDP & 5,736 & 22.55 & 20 & 5.31 & DDP \\
QM9 & Graph & 1,676 & 2.55 & 33 & 10.54 & Graph \\
 & DDP & 4,889 & 4.50 & 10 & 3.81 & DDP \\
 & Single & 8,869 & 4.50 & 7 & 22.93 & DDP \\
MD17 & DDP & 752 & 0.94 & 250 & 3.66 & DDP \\
 & Graph & 1,039 & 3.86 & 156 & 3.78 & DDP \\
 & Single & 4,580 & 1.46 & 53 & 3.59 & Single
\\
\bottomrule
\end{tabular}
\end{table}

\paragraph{The median and the most demanding epoch.}
On OC20, DDP reaches its largest peak at epoch 20, 22.55\% above its median. Graph reaches its peak at epoch 1, 12.04\% above its median. The largest Graph allocation on QM9 is 1,675.1~MiB, 2.55\% above its own median and below DDP's median of 4,678.6~MiB (Fig.~\ref{fig:trajectories}(f)).

\paragraph{Aspirin changes the ordering.}
With eight conformations in a full global batch, DDP assigns one to each rank. Its peak occurs at the last common epoch and lies 0.94\% above its median. Graph reaches its own peak at epoch 156, 3.86\% above its median. DDP uses the least memory on aspirin. Single finishes the same 250 epochs about four minutes sooner (Table~\ref{tab:budget-breaks}).

\subsection{Capacity boundaries and timing protocol}
\label{app:capacity-scaling}
\newcommand{\CapacityLimits}{%
DDP & 3,956 & 83,812 & 4,042 & 85,634 & 22.54 & 738.6\\
Graph & 23,908 & 506,516 & 23,994 & 508,338 & 22.06 & 1852.3\\}
\newcommand{\PairedRuns}{%
86 & 1,822 & 138.0 & 141.6 & 0.65 & 0.25\\
172 & 3,644 & 138.3 & 148.8 & 1.14 & 0.33\\
344 & 7,288 & 139.3 & 142.7 & 2.12 & 0.48\\
688 & 14,576 & 152.3 & 148.4 & 4.08 & 0.81\\
1,376 & 29,152 & 280.5 & 248.2 & 7.96 & 1.45\\
2,752 & 58,304 & 527.7 & 285.5 & 15.75 & 2.71\\
3,956 & 83,812 & 738.6 & 335.9 & 22.54 & 3.82\\
4,042 & 85,634 & OOM & 338.2 & OOM & 3.89\\}
\newcommand{\ScalingPhases}{%
1 & Single & 210.1 & 1.00 & 213.8 & 54.8 & 0.00 & 0.00 & 143.0 & 0.0\\
1 & Graph & 229.6 & 0.92 & 246.7 & 55.9 & 0.61 & 0.12 & 142.5 & 0.3\\
2 & DDP & 139.7 & 1.50 & 141.5 & 37.2 & 0.00 & 0.00 & 87.9 & 0.0\\
2 & Graph & 155.5 & 1.35 & 169.9 & 35.8 & 3.66 & 3.77 & 79.5 & 4.4\\
4 & DDP & 127.2 & 1.65 & 128.8 & 35.0 & 0.00 & 0.00 & 73.2 & 0.0\\
4 & Graph & 163.6 & 1.28 & 178.2 & 28.8 & 11.25 & 9.76 & 78.3 & 11.8\\
8 & DDP & 129.7 & 1.62 & 132.1 & 35.0 & 0.00 & 0.00 & 74.4 & 0.0\\
8 & Graph & 172.0 & 1.22 & 189.5 & 25.8 & 16.49 & 10.93 & 81.8 & 14.5\\}
\newcommand{\EightRankLayers}{%
Embedding & 1.73 & 1.08 & Block 4 & 1.23 & 1.08\\
Block 1 & 1.45 & 1.02 & Block 5 & 1.18 & 1.08\\
Block 2 & 1.34 & 1.08 & Block 6 & 1.03 & 0.98\\
Block 3 & 1.37 & 1.08 & Energy pool & 0.17 & 0.14\\}

From OC20 training record zero we form a connected $k\times1\times1$ supercell. Remapping the directed edges and image offsets preserves the original cutoff. For $k=1,2,3$ these edge lists and offsets match the native periodic neighbor builder. At every size we reuse the seed label so that the timed path includes a complete training update.

\begin{table}[!htbp]
\centering
\caption{Time and memory for identical periodic inputs on eight GPUs. Peak is the maximum live tensor allocation on any GPU. OOM denotes a CUDA out-of-memory error.}
\label{tab:capacity-matched}
\small\setlength{\tabcolsep}{2.8pt}
\begin{tabular}{@{}rrrrrr@{}}
\toprule
& & \multicolumn{2}{c}{Step (ms)} & \multicolumn{2}{c}{Peak (GiB/GPU)}\\
\cmidrule(lr){3-4}\cmidrule(l){5-6}
Atoms & Edges & DDP & Graph & DDP & Graph\\
\midrule
\PairedRuns
\bottomrule
\end{tabular}
\end{table}

Each fresh launch runs two warmups followed by five timed updates. For each update we take the slowest rank's duration. We double the cell count to bracket allocation failure, bisect to adjacent sizes and retest both endpoints in independent launches. Table~\ref{tab:capacity-matched} gives the median of the launch medians. DDP exhausts memory at 4,042 atoms. Graph peaks at 22.06~GiB per GPU on 23,908 atoms and exhausts memory at 23,994 atoms (508,338 edges).

\begin{table*}[!t]
\centering
\caption{Strong scaling on one batch of 11 OC20 structures. Step is the uninstrumented median in ms. Speedup is relative to native Single. Profile and phase times are means in ms on the slowest rank of each profiled update. Feature share is the sum of forward (F) and backward (B) node-feature all-reduce time divided by Profile. The full backward pass includes its feature sums and parameter-gradient synchronization.}
\label{tab:scaling-phases}
\small\setlength{\tabcolsep}{3pt}
\begin{tabular*}{\linewidth}{@{\extracolsep{\fill}}rlrrrrrrrr@{}}
\toprule
& & \multicolumn{2}{c}{Uninstrumented} & \multicolumn{6}{c}{Profiled update}\\
\cmidrule(lr){3-4}\cmidrule(l){5-10}
GPUs & Mode & Step & Speedup & Profile & Edge F & Feature F & Feature B & Backward & Feature (\%)\\
\midrule
\ScalingPhases
\bottomrule
\end{tabular*}
\end{table*}

\paragraph{Timing a fixed update.}
We preload the first 11 training records on the GPUs. Each RTX~4090 has 24~GiB of memory. PyTorch 2.4.0 and CUDA 11.8 run with TF32, NCCL peer-to-peer transport and InfiniBand disabled. Steps include ownership construction for Graph, forward and backward passes, and the AdamW update. Each configuration has three independent launches of three warmups, 12 uninstrumented updates and six profiled updates. On one GPU the whole-structure path uses native Single.

\paragraph{Phase timing on the critical rank.}
CUDA events bracket spherical harmonics, radial features, edge-degree embeddings and attention, including its projections. For each profiled update we read all phase timers from the rank with the longest synchronized wall time. Each direction has seven node-feature reductions. Their intervals include time spent waiting for peers. The scalar energy pool has a separate reduction, and DDP synchronizes parameter gradients during backward propagation. On eight GPUs the edge counts range from 988 to 6,166 per DDP rank and from 2,746 to 3,050 per Graph rank.

\newpage
\section{Distributed attention and energy derivatives}
\label{app:method}

\subsection{Softmax normalization across edge partitions}
\label{app:method-normalizer}
For one head and destination $i$, partition the incoming edges into disjoint sets $S_{ir}$ indexed by worker $r$. Each nonempty set has a positive mass $z_{ir}$ and a weighted value $t_{ir}$,
\begin{equation}
 z_{ir}=\sum_{e\in S_{ir}}\exp(s_e),\qquad
 t_{ir}=\sum_{e\in S_{ir}}\exp(s_e)v_e .
\end{equation}
The full message is $\sum_r t_{ir}/\sum_r z_{ir}$. To recover it from the locally normalized messages $t_{ir}/z_{ir}$, one must weight each by its share of the total mass, $z_{ir}/\sum_q z_{iq}$. Two partitions with the same number of edges can carry different masses because the logits determine the weights. The same factor multiplies every component of a vector value.

FlashAttention combines softmax statistics across tiles to recover exact attention in real arithmetic~\cite{flash}. In sequence models, RingAttention circulates key and value blocks between devices so each query can attend to remote tokens~\cite{ringattention}. For an atomic neighborhood split across workers, one could first find a shared maximum logit for each destination and head, use it to stabilize the exponential weights, then reduce the masses and weighted values. Graph instead places the complete neighborhood on its destination owner. That device computes the full softmax locally. The sum in Eq.~\eqref{eq:collective} exchanges the finished atom rows after the block. Each structure can have its own partition under the same attention rule.

\paragraph{Sensitivity to an edge logit.}
Write $p_e=\exp(s_e)/Z_i$. Holding the values fixed, differentiating Eq.~\eqref{eq:attn} with respect to one logit gives
\begin{equation}
 \frac{\partial m_i}{\partial s_e}=p_e(v_e-m_i),
 \qquad e\in\mathcal I(i).
\end{equation}
The derivative for one edge depends on the complete message $m_i$. Omitting an edge with a remote source therefore changes the derivatives for the other edges entering $i$. The owner reads the remote source row from the assembled $H^k$ to form both $s_e$ and $v_e$ and differentiate the full neighborhood locally. The equation describes attention before dropout. When dropout is active, the edge key selects the same post-normalization mask in both executions.

\subsection{The adjoint of feature assembly}
Let $Y_r$ be rank $r$'s block output before masking and $H_q=\sum_r M_rY_r$ the copy assembled on rank $q$. For an objective $J$ using these copies, let $A_q=\partial J/\partial H_q$ be the incoming derivative on rank $q$. Using the Frobenius inner product $\langle\cdot,\cdot\rangle$, the variation in $J$ is
\begin{align}
 \delta J &= \sum_q \Big\langle A_q,\sum_r M_r\,\delta Y_r\Big\rangle \notag\\
 &= \sum_r\Big\langle M_r\sum_q A_q,\delta Y_r\Big\rangle .
 \label{eq:app-assembly-adjoint}
\end{align}
Each diagonal mask equals its transpose. The owner of a row thus receives derivatives from every use of that row, including uses as a source on other devices. The mask gives every other rank zero derivative for that output row. A rank with no destinations contributes zero in the forward sum and participates in the same backward collective.

At the final scalar, the same loss on $P$ ranks supplies $P$ identical seeds. Inside the block, each worker used its own set of incoming edges, so its derivative $A_q$ can differ from those on other workers. Equation~\eqref{eq:app-assembly-adjoint} adds all these downstream contributions. Dividing that sum by $P$ at every block would attenuate the gradients with depth. Section~\ref{sec:method-update} accounts for the replicated loss with a single parameter-gradient average after accumulation.

\subsection{Coordinate derivatives on two owners}
Consider atoms $a$ and $b$, with one directed edge in each direction. Rank one owns destination $a$ and rank two owns $b$. Let the two local energy contributions be differentiable radial functions $\phi$ and $\psi$. With $d=\lVert\mathbf x_b-\mathbf x_a\rVert>0$ and $\mathbf h=(\mathbf x_b-\mathbf x_a)/d$, the total energy at the shared geometry is $U=\phi(d)+\psi(d)$. The force on $a$ is
\begin{equation}
 -\frac{\partial U}{\partial\mathbf x_a}
   = \phi'(d)\,\mathbf h+\psi'(d)\,\mathbf h .
\end{equation}
The owner of $a$ supplies the $\phi'$ term. The owner of $b$ supplies the $\psi'$ term because it uses $a$ as a source. Summing the position derivatives across ranks retains both terms and gives the opposite force on $b$. In a stack of blocks, the chain rule adds paths through remote atom features. The same sum over input position copies collects their contributions. Each atom enters scalar pooling on its owner, while its force depends on every rank that used its coordinates.

Section~\ref{sec:exp-verification} tests both derivatives on molecular geometries. A fixed-topology displacement compares one predicted force component with a central difference of the energy. Backpropagation through the force loss then checks how the predicted forces change with the network parameters.

\subsection{Rotating a structure}
Rotate a structure with fixed directed edges by $R$. For a periodic structure, rotate its cell with the positions so that each displacement transforms as $\mathbf d_e\mapsto R\mathbf d_e$. In the original Equiformer~\cite{equiformer}, rotations act on the components of an atom feature through its representation at that depth. If atom features occupy rows and $D_k(R)$ is the representation matrix, the full feature matrix transforms as $H^k\mapsto H^kD_k(R)^\top$.

The ownership mask selects rows. Writing $C_r=M_r H^k$ for one rank's contribution, the corresponding contribution on the rotated structure is
\begin{equation}
  M_r\big(H^k D_k(R)^\top\big)
       = C_r D_k(R)^\top .
\end{equation}
Row assembly therefore commutes with rotation. In the next block, each destination has the same incoming edge list in both frames. Its scalar logits are invariant and the weighted sum of equivariant values transforms like those values. Applying this argument through the final block leaves the scalar energy invariant. Each other structure in the batch has its own disjoint edges.

For MD17, let $E$ be the predicted energy and $\delta\mathbf x_i$ an arbitrary displacement of one atom with the other positions fixed. After a rigid rotation and translation, the corresponding displacement is $R\,\delta\mathbf x_i$. Equating the first variations of $E$ in the two frames gives
\begin{equation}
 \widehat{\mathbf F}_i(RX+\mathbf t)\cdot R\,\delta\mathbf x_i
   = \widehat{\mathbf F}_i(X)\cdot\delta\mathbf x_i .
\end{equation}
Since $R$ is orthogonal and the equality holds for every displacement, the force on the rotated structure is $R\widehat{\mathbf F}_i(X)$. The sum in Eq.~\eqref{eq:method-forces} preserves this transformation for every contribution, including those from ranks that use $i$ as a source. This derivation assumes fixed graph topology. Section~\ref{sec:exp-verification} checks the implemented derivative by displacing one coordinate under that assumption.

\subsection{Feature payloads and measured collective times}
\label{app:method-payload}
The 11 OC20 structures in Table~\ref{tab:owners} contain 1,090 atoms. The embedding and first five blocks emit 256 scalars and 128 degree-one channels per atom, for a width of $256+3\times128=640$. Block six emits 512 scalars per atom and the energy pool emits one per structure.

\begin{table}[tb]
\centering
\caption{Graph collectives on the fixed OC20 batch with eight GPUs. Each site makes one call per direction. The entry count is per rank and call. Each launch measures six updates on the slowest rank at each step. We report the median of the two launch medians.}
\label{tab:app-oc-payload}
\small\setlength{\tabcolsep}{4pt}
\begin{tabular}{@{}lrrr@{}}
\toprule
Site & FP32 entries & Forward (ms) & Backward (ms) \\
\midrule
Embedding & 697,600 & 1.73 & 1.08 \\
Block 1 & 697,600 & 1.45 & 1.02 \\
Block 2 & 697,600 & 1.34 & 1.08 \\
Block 3 & 697,600 & 1.37 & 1.08 \\
Block 4 & 697,600 & 1.23 & 1.08 \\
Block 5 & 697,600 & 1.18 & 1.08 \\
Block 6 & 558,080 & 1.03 & 0.98 \\
Energy pool & 11 & 0.17 & 0.14 \\
\midrule All operands & 4,743,691 &  & 
\\
\bottomrule
\end{tabular}
\end{table}

The largest operand in Table~\ref{tab:app-oc-payload} holds 697,600 FP32 values (2.66~MiB). The eight forward calls total 4,743,691 values (18.10~MiB) per rank. Every rank supplies the same buffer shapes, although it owns between 134 and 139 atoms. The embedding and the first five blocks have equal payloads, with median forward times ranging from 1.18 to 1.73~ms. The energy pool exchanges 11 scalars in 0.17~ms. Table~\ref{tab:scaling-phases} sums the intervals within each step to measure their share of update time, including time spent waiting for peers.

With eight attention heads, edge logits occupy $23{,}236\times8=185{,}888$ entries for the full batch and 24,400 on the busiest owner (3,050 incoming edges). Edge storage follows each rank's assigned work, while every assembled node buffer retains one row per atom.

\end{document}